\documentclass{article}
\usepackage{agnr_preprint,times}
\agnrfinalcopy

\usepackage{amsmath,amssymb,amsthm,bm,mathtools}
\usepackage{booktabs}
\usepackage{multirow}
\usepackage{graphicx}
\usepackage{wrapfig}
\usepackage{subcaption}
\usepackage{float}
\usepackage{hyperref}
\hypersetup{colorlinks=true, citecolor=teal, linkcolor=purple,
  pdftitle={Fourier-Dual Gaussian Representations for 3D Non-Cartesian Parallel MRI Reconstruction},
  pdfauthor={Qiaoxin Li, Pierre-Antoine Comby, Chaithya Giliyar Radhakrishna, Philippe Ciuciu}}
\usepackage{url}
\usepackage{tabularray}
\DeclareMathAlphabet{\mathsc}{OT1}{cmr}{m}{sc}
\newtheorem{lemma}{Lemma}
\newtheorem{proposition}{Proposition}
\theoremstyle{remark}

\newcommand{\R}{\mathbb{R}}
\newcommand{\C}{\mathbb{C}}
\newcommand{\kv}{\bm{k}}
\newcommand{\rv}{\bm{r}}
\newcommand{\qv}{\bm{q}}

\newcommand{\muv}{\bm{\mu}}
\newcommand{\Sig}{\bm{\Sigma}}

\newcommand{\diag}{\operatorname{diag}}
\DeclareMathOperator*{\argmin}{arg\,min}

\title{Fourier-Dual Gaussian Representations\\ for 3D Non-Cartesian Parallel\\ MRI Reconstruction}
\author{
Qiaoxin Li$^{1,2,*}$ \quad
Pierre-Antoine Comby$^{1,2,*}$ \quad
Chaithya Giliyar Radhakrishna$^{1,2}$ \quad
Philippe Ciuciu$^{1,2,\dagger}$ \\
\normalfont\small $^1$MIND, Inria, CEA, Universit\'e Paris-Saclay, Gif-sur-Yvette, France \\
\normalfont\small $^2$NeuroSpin, CEA, Universit\'e Paris-Saclay, Gif-sur-Yvette, France \\
\normalfont\small $^*$Equal contribution. \quad $^\dagger$Corresponding author: \texttt{philippe.ciuciu@cea.fr}
}

\begin{document}

\maketitle
\begin{abstract}

Gaussian primitives are an attractive continuous representation for MRI reconstruction because their Fourier transform is available in closed form, enabling fitting directly to the measured spatial-frequency ($k$-space) samples. 
However, existing Gaussian-based MRI reconstruction methods do not fully exploit this: they either rasterize an image inside the forward model or use a parallel imaging formulation whose cost grows with the number of coils.
They also parameterize each primitive by its amplitude, which couples its integral to its spatial extent and degrades the conditioning of the fit in \(k\)-space.

We propose a Fourier-dual representation for 3D non-Cartesian parallel MRI, where optimization never rasterizes the image: (i) Integral-Parameterized Gaussians (IPG) decouple the amplitude from the covariance: for a single primitive, we prove that this lowers the best condition number reachable by diagonal preconditioning, most strongly for center-weighted trajectories; (ii) coil sensitivities are expressed in a compact Fourier basis for direct measurement at arbitrary $k$-space locations from a single shared Gaussian representation; (iii) a continuous total variation prior is estimated by Monte Carlo sampling of analytical spatial gradients.

On 19 simulated 3D brain volumes, the method obtains the highest PSNR and SSIM  against compressed sensing, a scan-specific implicit neural representation (INR) and parameter-matched Gaussian baselines. A 3T phantom acquisition confirms the lowest held-out \(k\)-space error.

\end{abstract}

\section{Introduction}\label{sec:intro}
\subsection{MR Image Reconstruction}
Magnetic Resonance Imaging (MRI) is an unparalleled imaging technique for soft tissues, notably the human brain.
MRI detects signals from hydrogen spins that precess and emit radiofrequency signals at a frequency directly proportional to the applied magnetic field.
There are many subtleties and skills involved in acquiring the MRI signal \citep{brown_magnetic_2014}, but the overall process can be summarized as the collection of data in the spatial frequency domain (k-space) of an imaged object magnetization \(\rho(\bm{r})\).
The signal is acquired through multiple receiving coils, and after some early processing, the forward model relies on the Fourier transform as follows: 
\begin{equation}
    y_{c,m} 
    =
    \int_{\R^3}
    s_c(\rv)\rho(\rv)
    e^{-i2\pi\kv_m^{\top}\rv}
    \,\mathrm d\rv
    + \varepsilon_{c,m},
    \qquad m=1,\ldots,M ,
    \label{eq:signal}
\end{equation}
where $\rho:\R^{3}\rightarrow\C$ denotes the continuous complex-valued object to be reconstructed and
$s_c:\R^{3}\rightarrow\C$ the receiving sensitivity of the coil \(c\in\{1,\ldots,C\}\). 
$\rv$ and $\kv$ are the normalized spatial and spectral coordinates, respectively. During an MRI exam, we sample the coordinates $\bm{K} = {(\kv_m)}_{1\ldots M}$ and get the k-space measurements $\bm{y}={(y_{c,m})}_{c,m} \in \mathbb{C}^{C\times M}$, corrupted by additive noise $\bm{\varepsilon}= {(\varepsilon_{c,m})}_{c,m}$.

Non-Cartesian sampling patterns allow for more degrees of freedom in undersampling of the $k$-space, and combined with suitable reconstruction algorithms, maintain image clarity even at high acceleration factors~\citep{chaithya_optimizing_2022,eggers_chapter_2022}. 
More precisely,~\eqref{eq:signal} is usually discretized and solved on a finite grid using  a nonuniform fast Fourier transform (NUFFT,~\cite{fessler2003nufft,comby2025mri}), optimizing the following loss in the image domain:
\begin{equation}
     \widehat{\bm{\rho}} = \arg\min_{\bm{\rho} \in \mathbb{C}^N} \frac{1}{2} \sum_{c=1}^C \Big\|\mathcal{F}_{\!\!\bm{K}}{S_c\bm{\rho}} - \bm{y_c}\Big\|_2^2 +  g_\lambda(\bm{\rho}),
    \label{eq:classic-cs}
  \end{equation}
  
with \(\mathcal{F}_{\bm{K}}\) the Fourier transform sampled along the k-space trajectory \(\bm{K}\), and \(S_c \in \mathbb{C}^N \) is the \(c\)-th coil sensitivity map (CSM) discretized at the same resolution as \(\bm{\rho}\), \(\bm{y}_c\) is the corresponding measured $k$-space, finally  \(g_\lambda\) a regularization term parameterized by \(\lambda\).

Eq.~\eqref{eq:classic-cs} links the reconstruction to a fixed grid, setting both the resolution and the number of unknowns, and only solves a discrete approximation of Eq.~\eqref{eq:signal}.

\subsection{Continuous Representation and Related Work}

An alternative is to parameterize the image directly as a continuous function.
Implicit neural representations (INRs) use a coordinate-based neural network for this purpose~\citep{mueller2022instant,shen2022nerp,li2026dd}, and can estimate coil sensitivities jointly~\citep{feng2024imjense}, but their MRI forward model still requires rasterizing (sampling the image back to a voxel grid) and a numerical Fourier transform.

Gaussian representations provide an explicit alternative~\citep{kerbl20233dgs}, and have already been adapted to CT~\citep{zha2024r2gaussian} and MRI~\citep{peng2026gaussianmri}.
It can be traced back to classical blob bases~\citep{lewitt1990blobs} and off-the-grid reconstruction~\citep{ongie2016offgrid}.
An image is a collection of Gaussian primitives with learnable centers, covariances, orientations, and complex coefficients.
Its Fourier transform is closed form: the covariance sets a Gaussian spectral envelope, and the center acts as a complex phasor. 
Then, the data consistency term in Eq.~\eqref{eq:classic-cs} is evaluated directly at the measured $k$-space samples without rasterization. 

Analytical parallel imaging has also been explored, but with different
trade-offs. MR-BLOB~\citep{singh2024mrblob} models coil sensitivities with
isotropic Gaussians at the cost of a restrictive sensitivity representation and increasing complexity as more components are used. Back-to-Basis
(B2B)~\citep{Singh2026_df1ab44d} instead assigns coil-specific complex coefficients to shared Gaussian geometry, but its parameter count grows with the number of coils.

Low-order spectral coil models are classical in parallel imaging, e.g.\ Sobolev-weighted Fourier coefficients in NLINV~\citep{uecker2008nlinv} and sinusoids in analytical phantoms~\citep{guerquin2012phantoms}; we use such a model to keep Fourier evaluation analytical without duplicating object-side parameters across coils.

\begin{figure}[t]
\centering
\includegraphics[width=\textwidth]{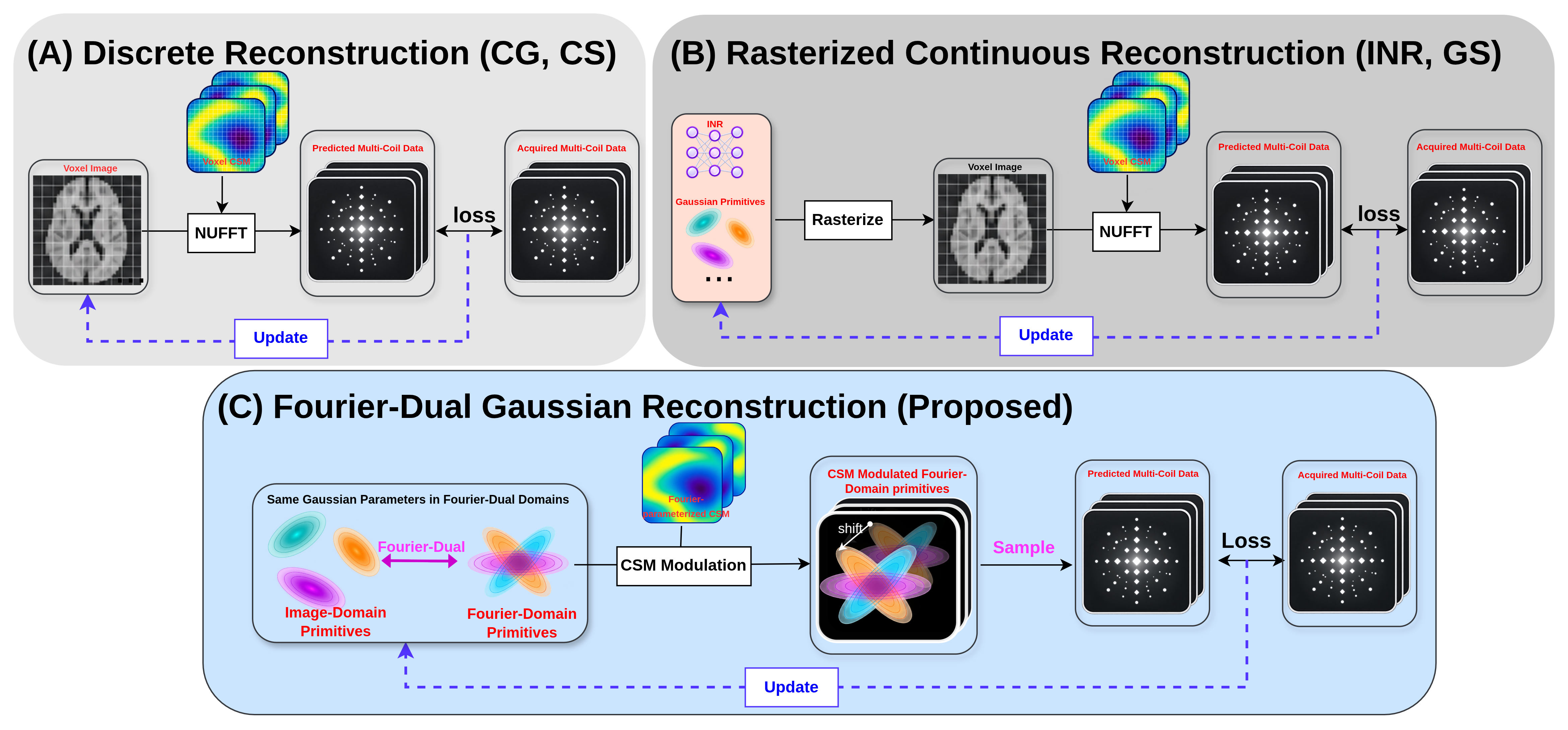}
\caption{
Overview of three reconstruction pathways.
(A) Voxel-based methods optimize a discrete image and evaluate the sampled
multi-coil Fourier operator.
(B) Typical continuous-representation pipeline (INR, GS) first rasterizes
onto a voxel grid before Fourier-domain data consistency.
(C) The proposed Fourier-dual formulation evaluates analytically in the Fourier domain. Coils sensitivities act as spectral
shifts, and the signal is evaluated only at the acquired coordinates.
Gradients propagate directly to the continuous primitive parameters without an intermediate rasterization step.
}\label{fig:architecture}
\end{figure}

\subsection{Contributions and paper organization}

We formulate the multi-coil image as a continuous representation, using a dual formulation between image and k-space:
it combines integral-parameterized Gaussian primitives for the object with a compact Fourier representation for the coil sensitivities.
This allows for closed-form evaluation of the continuous object directly on the non-Cartesian multi-coil k-space measurements.
Furthermore, the continuous spatial regularization avoids reintroducing a voxel grid during optimization. 
Figure~\ref{fig:architecture} contrasts the resulting reconstruction path with conventional discrete reconstruction and continuous representations that are rasterized before Fourier-domain data consistency.
The resulting framework has three main components.
\paragraph{Integral-parameterized Gaussians.} 
Gaussian primitives can be parameterized in several equivalent ways.
In Section~\ref{sec:gaussian_primitives}, we recall the conventional parameterization by peak amplitude (APG), and instead propose to parameterize the integral of the Gaussian function (IPG).
We also prove both theoretically and in simulation that IPG is better conditioned than APG. Using radial or cone trajectory, the conditioning number is reduced by an order of magnitude, even under optimal diagonal preconditioning. (Section~\ref{sec:ipg-cond}, Appendix~\ref{app:conditioning}).
\paragraph{Fourier sensitivity encoding.} 
To preserve analytical Fourier evaluation under parallel imaging, we represent each coil sensitivity using a compact low-frequency Fourier expansion, following the sinusoidal sensitivity model of \citet{guerquin2012phantoms}. 
Sensitivity modulation then becomes a set of spectral shifts of the same analytical object representation, allowing Gaussian evaluations to be shared across coils.
The resulting multi-coil forward model is derived in Section~\ref{sec:fourier_csm}.
\paragraph{Continuous spatial regularization.}
Spatial priors such as total variation (TV) are usually evaluated on voxel grids, which would reintroduce rasterization during optimization.
Because the Gaussian representation has analytical spatial derivatives, in Section~\ref{sec:objective}, we instead compute an unbiased Monte-Carlo estimator of the continuous TV.
In our setting it is \(2.8\times\) faster than rasterized TV, with a slightly higher PSNR.

Finally, Section~\ref{sec:results} compares against variational, INR, and Gaussian-based reconstruction methods, and decomposes the gain over each contribution with single-factor ablations.
Additional reconstruction results (AF-4, 3D-cones trajectories, further subjects) are in Appendix~\ref{app:additional_results}, representation capacity and computational cost in Appendix~\ref{app:scaling}, the data-consistency term in Appendix~\ref{app:data_term}, and the coil-sensitivity study in Appendix~\ref{app:csm_parameterization}.

\section{Methods}\label{sec:method}
\subsection{Fourier-Dual Integral-Parameterized Gaussians}\label{sec:gaussian_primitives}
The continuous image \(\rho(\bm{r})\)  is parameterized as a sum of Gaussian primitives \(\rho(\bm{r})= \sum_{n=1}^{N_g} \psi_n( \bm{r})\), with 
\begin{equation}
  \label{eq:apg-image}
  \psi_n(\bm{r}) = \psi(a_n, \bm{\mu}_n, \bm{\Sigma}_n,  \bm{r}) = a_n \exp\left[
    -\frac12 {(\bm{r}-\bm{\mu}_n)}^\top \bm{\Sigma}_n^{-1}(\bm{r}-\bm{\mu}_n) 
  \right]. \tag{APG-image}
\end{equation}
Hereafter we refer to this formulation as \emph{Amplitude Parameterized Gaussian} (APG).
Following standard Gaussian splatting practice~\citep{kerbl20233dgs}, we further parameterize the covariance matrix by its principal standard deviations and its orientation using quaternions:
\begin{equation}
    \Sig_n = \bm{R}(\qv_n)
    \operatorname{diag}\!\left(\sigma_{x,n}^2, \sigma_{y,n}^2,\sigma_{z,n}^2\right)
    \bm{R}{(\qv_n)}^{\top},
    \label{eq:covariance}
\end{equation}
where $ \qv_n = \frac{\widetilde{\qv}_n}{\|\widetilde{\qv}_n\|}$ is the unit quaternion obtained from the trainable quaternion $\widetilde{\qv}_n$.
The principal standard deviations \({(\sigma_{d,n})}_{d=x,y,z}\) are parameterized as \(\sigma_{d,n} = \exp(\zeta_{d,n})\) with the constraint \(\zeta_{d,n} \in [\log(\sigma_{\min}), \log(\sigma_{\max})]\).

\begin{figure}[htb]
    \centering
    \begin{minipage}[c]{0.5\textwidth}
    \includegraphics[width=\linewidth]{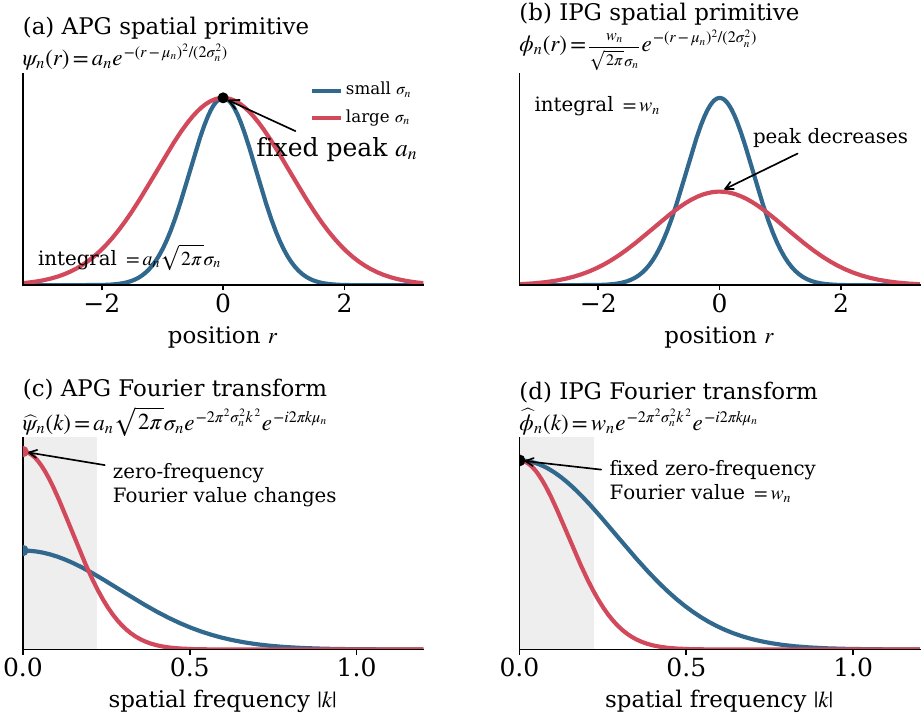}
    \vspace*{-2em}
    \end{minipage}\hfill
    \begin{minipage}[c]{0.45\textwidth}
    \caption{\small
    One-dimensional comparison of APG and IPG under two spatial scales.
    For APG, changing scale at fixed peak coefficient changes both the spatial
    integral and zero frequency Fourier value. For IPG, changing scale at fixed
    integral preserves the zero frequency value while modifying the spatial peak and spectral
    bandwidth.}\label{fig:apg_ipg}
    \end{minipage}
\end{figure}

Overall, APG optimizes the Gaussian mixture parameters \(\Theta=(\theta_1, \dots, \theta_{N_g})\)  with \(\theta_n=(a_n, \bm{\zeta}_n,\widetilde{\qv}_n, \muv_n)\), and its primitives admit the following Fourier transform
\begin{equation}
  \label{eq:apg-kspace}
  \widehat{\psi}_n(\bm{k}) = a_n \underbrace{{(2\pi)}^{\frac{3}{2}}|\bm{\Sigma}_n|^{\frac12}}_{Z_n} \exp\left[
    -i2\pi \bm{k}^\top\bm{\mu}_n\right]\exp\left[
    -2\pi^2 \bm{k}^\top \bm{\Sigma}_n\bm{k}
  \right] \tag{APG-kspace}
\end{equation}
In the APG setup, the zero-frequency value,  \(\hat{\psi}_n(0) = \int_{\mathbb{R}^d}^{}\psi_n(\bm{r})\mathrm{d}\bm{r} = a_{n}Z_{n}\), depends jointly on its amplitude and covariance (Fig~\ref{fig:apg_ipg},~\ref{app:conditioning}).
In other words, the peak amplitude in k-space is also the integral of the image.

Section~\ref{sec:ipg-cond} will show that this coupling degrades the conditioning of a direct \(k\)-space fit.
Prior Gaussian MRI methods have been limiting themselves to fitting their parameters in the image domain and getting the associated k-space using the NUFFT on a rasterized image~\citep{peng2026gaussianmri}.

Instead, we propose to learn the parameters directly in the k-space.
To do so, we fit directly the integral/k-space amplitude  \(w_n = a_n Z_n\) as a single parameter. This ``flips the duality'' and we have the following formulation for \emph{Integral parameterized Gaussian}~(IPG):
\begin{align}
  \phi_n(\bm{r}) &= \frac{w_n}{Z_n}\exp\left[
    -\frac12 {(\bm{r}-\bm{\mu}_n)}^\top \bm{\Sigma}_n^{-1}(\bm{r}-\bm{\mu}_n)
  \right], \label{eq:ipg-image}\tag{IPG-image}\\
  \widehat{\phi}_n(\bm{k}) &= w_n \exp\left[
    -i2\pi \bm{k}^\top\bm{\mu}_n\right]\exp\left[
    -2\pi^2 \bm{k}^\top \bm{\Sigma}_n\bm{k}
  \right]. \label{eq:ipg-kspace}\tag{IPG-kspace}
\end{align}
IPG are parameterized by  \(\theta_n = (w_n,\bm{\zeta}_n, \tilde{\bm{q}}_n, \muv)\), and \(w_n\) is independent of \(\Sig_n\): \(\widehat{\phi}_n(0)= w_n\), Figure~\ref{fig:apg_ipg} illustrates the two parameterizations in 1D, and showcases the duality between the two formulation.

\subsection{Conditioning of APG and IPG formulation}\label{sec:ipg-cond}
APG and IPG describe the same images; they differ only in the trainable amplitude, the peak $a$, or the integral $w=aZ$.
We quantify how this choice couples a primitive's energy to its scale in the $k$-space data-consistency loss, under the following three assumptions (Appendix~\ref{app:cond-setting}): (A1) an isotropic primitive, $\Sig=\sigma^2\bm I$, $\sigma=e^{\zeta}$; (A2) a single primitive; (A3) the Gauss--Newton model $\bm H=\operatorname{Re}(\bm J^{\mathsf{H}}\bm J)$ of an unweighted $\ell_2$ loss.

Under (A1), both models have spectrum $\widehat\phi=w\,\widehat g$ with $\widehat g(\kv)=e^{-i2\pi\kv^\top\muv}e^{-s/2}$ and $s={(2\pi\sigma\|\kv\|)}^2$. Let $\gamma:=\partial\log w/\partial\zeta$, which equals $0$ for IPG and $3$ for APG.
Writing the amplitude as $w=e^{\omega+i\varphi}$, the Jacobian columns are $\partial_\omega\widehat\phi=w\widehat g$, $\partial_\zeta\widehat\phi=w(\gamma-s)\widehat g$, and similarly for $\varphi$ and $\muv$ (Eq.~\eqref{eq:cond-jac}). Averages below are taken under the measure $\nu\propto e^{-s}$ over the acquired samples, i.e., weighted by the primitive's own spectral envelope. For centro-symmetric sampling (Cartesian, radial, cones), $\bm H$ couples only the log-magnitude $\omega$ and the log-scale $\zeta$ (Proposition~\ref{prop:block}), with correlation
\begin{equation}
  |c|=\frac{|t|}{\sqrt{1+t^2}},\qquad t=\frac{\gamma-\mathbb{E}_\nu[s]}{\sqrt{\operatorname{Var}_\nu[s]}}.
  \label{eq:main-coupling}
\end{equation}
The smallest condition number reachable by any diagonal preconditioner, such as Adam's, is $\kappa^\star=(1+|c|)/(1-|c|)={(|t|+\sqrt{1+t^2})}^2$ (Lemma~\ref{lem:jacobi}, Proposition~\ref{prop:coupling}). It increases with $|t|$, so IPG ($\gamma=0$) is better conditioned than APG ($\gamma=3$) if and only if $\mathbb{E}_\nu[s]\le 3/2$.

This condition holds for any trajectory with sampling density $\|\kv\|^{-p}$, $p\ge0$: under $\nu$, $s$ follows a Gamma law of shape $q=(3-p)/2$ truncated to $[0,T]$, $T=4\pi^2\sigma^2k_{\max}^2$, hence $\mathbb{E}_\nu[s]<q\le3/2$ (Proposition~\ref{prop:density}). IPG is therefore never worse than APG.
Furthermore, when the primitive lies well inside the sampled band ($T\to\infty$),
\begin{equation}
  \kappa^\star_{\mathrm{IPG}}\to{\left(\sqrt q+\sqrt{1+q}\right)}^2,\qquad
  \kappa^\star_{\mathrm{APG}}\to{\left(\tfrac{3-q}{\sqrt q}+\sqrt{1+\tfrac{{(3-q)}^2}{q}}\right)}^2 .
  \label{eq:main-kstar-limit}
\end{equation}
The advantage of IPG comes from the concentration of samples at low frequencies. Table~\ref{tab:cond} shows that the two coincide for uniform sampling, while IPG is an order of magnitude better for 3D radial sampling ($\kappa^\star=3.7$ vs.\ $52$). This is a per-primitive result: interactions between primitives affect both parameterizations alike and are not captured, but the single-primitive value remains a floor for the full problem (Appendix~\ref{app:cond-beyond}).

\begin{table}[hbt]
\centering
\caption{Energy--scale correlation $|c|$ and optimal diagonally-scaled
condition number $\kappa^\star=(1+|c|)/(1-|c|)$ of the energy--scale block
(Proposition~\ref{prop:coupling}, Appendix~\ref{app:conditioning}) for IPG and APG.
Model for a sampling density $\|\bm{k}\|^{-p}$ as a function of the product \(\sigma k_{\max}\), when \(\sigma k_{\max} \ge 1/2\), the primitive envelope lies well inside the acquired frequencies. Lower is better; $\kappa^\star=1$ means complete decoupling.}\label{tab:cond}
\footnotesize
\begin{tabular}{@{}l cc c cc cc@{}}
\toprule
 & \multicolumn{2}{c}{$|c|$, $\sigma k_{\max}\ge1/2$} & & \multicolumn{2}{c}{$\kappa^\star$, $\sigma k_{\max}\ge1/2$} & \multicolumn{2}{c}{$\kappa^\star$, $\sigma k_{\max}=1/4$} \\
\cmidrule(lr){2-3}\cmidrule(lr){5-6}\cmidrule(l){7-8}
Sampling density & IPG & APG & & IPG & APG & IPG & APG \\
\midrule
Uniform ($p=0$)                  & 0.78 & 0.78 & & 7.9 & 7.9 & \textbf{12.6} & 39.0 \\
Variable density ($p=1$)         & \textbf{0.71} & 0.89 & & \textbf{5.8} & 17.9 & \textbf{8.1} & 53.8 \\
3D radial / cones ($p=2$, used here) & \textbf{0.58} & 0.96 & & \textbf{3.7} & 52.0 & \textbf{4.5} & 102 \\
\bottomrule
\end{tabular}
\end{table}

\subsection{Analytical Fourier Coil-Sensitivity Encoding}\label{sec:fourier_csm}
Spatially smooth coil sensitivities motivate compact spectral models and local convolutional relations in multi-coil $k$-space, as exploited by GRAPPA and SPIRiT~\citep{griswold2002generalized,lustig10iterative}.
Following the sinusoidal coil sensitivity model of \citet{guerquin2012phantoms}, we represent each coil sensitivity in a shared set of $L$ spatial frequencies, where $L$ denotes the total number of basis functions per coil,
\begin{equation} s_c(\rv) = \sum_{\ell=1}^{L} \beta_{c,\ell}\, e^{\,i2\pi\kv_\ell^{\top}\rv},
    \label{eq:csm}
\end{equation}
where $\kv_\ell$ is the shared frequency support across coils and $\beta_{c,\ell}\in\C$ is coil-specific.
Substituting Eq.~\eqref{eq:csm} into Eq.~\eqref{eq:signal} and using the
Fourier modulation identity \(
    \mathcal F
    \left\{
        e^{i2\pi\kv'^{\top}\rv}\rho(\rv)
    \right\}(\kv)
    =
    \widehat{\rho}(\kv-\kv')
\):
\begin{equation}
    y^{\mathrm{pred}}_{c,m}(\Theta)
    =
    \sum_{\ell=1}^{L}
    \beta_{c,\ell}
    \widehat{\rho}_{\Theta}
    \!\left(\kv_m-\kv_\ell\right).
    \label{eq:multicoil}
\end{equation}
For the Fourier sensitivity model, the multi-coil operator requires evaluating
Eq.~\eqref{eq:ipg-kspace} at the shifted coordinates \(\widetilde{\kv}_{\ell m}=\kv_m-\kv_\ell\).
These coordinates depend only on the acquisition trajectory and the fixed sensitivity-frequency dictionary and are therefore reused throughout optimization. The object spectrum is evaluated once per shifted coordinate and shared by all coils, costing $\mathcal O(LM(N_g+C))$ instead of $\mathcal{O}(L M N_g C)$ for a per-coil evaluation. (Appendix~\ref{app:csm_parameterization}).

We estimate coil-sensitivity maps \(S_c^{\rm ref}\) using ESPIRiT \citep{uecker2014espirit} and fit their coefficients on a uniform low-frequency Fourier lattice: 
\begin{equation}
 \forall c=1,\ldots, C \quad \bm{\beta}_c = \arg\min_{\bm{\beta}\in \mathbb{C}^{L}} \|\bm\beta - \bm{P}_L \bm{F} S_c^{\rm ref}\|_2^2 + \lambda_\beta \|\bm\beta\|_2^2 = \frac{\bm{P}_L\bm{F}S_c^{\rm ref}}{1+\lambda_\beta}
\end{equation}
Where \(\bm{F}\) is the Cartesian FFT matrix, and \(\bm{P}_L\) selects \(L\) spatial frequencies via masking.
In practice, we used a spherical mask with \(L=125\) and \(\lambda_\beta=10^{-3}\).

\subsection{Continuous Reconstruction Objective}\label{sec:objective}
We optimize the Gaussian parameters with an objective combining data in \(k\)-space (\(\mathcal{L}_{\rm DC}\)) and a continuous image-domain regularizer (\(\mathcal{R}_{\rm TV}\)), evaluated from analytical spatial derivatives of the IPG representation: 
\begin{equation}
    \mathcal L(\Theta) = \mathcal L_{\mathrm{DC}}(\Theta) + \lambda_{\mathrm{TV}}\mathcal R_{\mathrm{TV}}^{\mathrm{MC}}(\Theta)
\end{equation} We further define those terms below.
\paragraph{Data consistency.}
Let \(r_{c,m}(\Theta) = y^{\mathrm{pred}}_{c,m}(\Theta)-y_{c,m}\) denote the complex residual for coil $c$ and sample $m$.
We apply the Huber penalty $\psi_\delta$ to the residual magnitude, with an adapted threshold for the residual scale at each optimization step, and normalize by the measurement magnitude:
\begin{equation}
    \mathcal L_{\mathrm{DC}}(\Theta) =
    \frac{\sum_{c,m}\psi_{\delta}\left(|r_{c,m}(\Theta)|\right)}
    {\delta\sum_{c,m}|y_{c,m}|},
    \qquad
    \delta =\alpha_{\mathrm H}\,
    \operatorname{sg}\!\left[\max\!\left(\operatorname{median}_{c,m} |r_{c,m}|,\epsilon_{\mathrm H}\right)\right],
    \label{eq:loss-huber}
\end{equation}
where $\alpha_{\mathrm H}=1$ is the Huber threshold factor, $\epsilon_{\mathrm H}=10^{-12}$, and
$\operatorname{sg}[\cdot]$ denotes stop-gradient, so that the threshold follows the residual scale but is constant during differentiation.
Because $\delta$ tracks the median residual, a fixed fraction of residuals stays in the linear Huber regime throughout optimization. Appendix~\ref{app:loss} compares this term with L1 and L2 data terms across noise levels and motivates these settings.
\paragraph{Regularization using Monte Carlo Total Variation.}
The continuous TV of a Gaussian mixture has no closed form, but its spatial gradient does (Eq.~\eqref{eq:grad-phi-r}, Appendix~\ref{app:grads}), so we estimate the TV by Monte Carlo sampling without finite differences or rasterization, with $\|\nabla_{\rv}\rho\|_2^2=\sum_d|\partial_d\rho|^2$ for complex $\rho$:
\begin{equation}
    \mathcal R_{\mathrm{TV}}^{\mathrm{MC}}(\Theta)
    =\frac{1}{N_{\mathrm{TV}}}
    \sum_{j=1}^{N_{\mathrm{TV}}}\!\!
    \sqrt{\left\| \nabla_{\rv}\rho_\Theta(\rv_j) \right\|_2^2 +  \epsilon_{\mathrm{TV}}^2}
   \to\mathcal R_{\mathrm{TV}}(\Theta) =\frac{1}{|\Omega|}
    \int_{\Omega}\!\!\!\sqrt{ \left\|\nabla_{\rv}\rho_\Theta(\rv)\right\|_2^2 + \epsilon_{\mathrm{TV}}^2}
    \,\mathrm d\rv 
    \label{eq:mc-tv}
\end{equation}
with $\rv_j\sim\operatorname{Unif}(\Omega)$ drawn independently at each step over the reconstruction domain $\Omega$, so \(\mathbb E [ \mathcal R_{\mathrm{TV}}^{\mathrm{MC}}(\Theta) ]=\mathcal R_{\mathrm{TV}}(\Theta)\).
Since $\nabla_{\rv}\rho_\Theta\neq0$ almost everywhere and the norm is Lipschitz, the stochastic gradient is also unbiased.
We use \(N_{\mathrm{TV}}=8192\), the best runtime--accuracy compromise (Fig.~\ref{fig:tv_pareto}); the role of \(\epsilon_{\mathrm{TV}}\) is discussed in Appendix~\ref{app:loss}.
\subsection{Optimization and Efficient Evaluation}\label{sec:optimization}
\paragraph{Staged optimization}
From an early-stopped, grid-based conjugate-gradient (CG) image, we sample the primitive centers \(\muv\) and estimate the initial complex coefficients \(w\) by ridge least-squares. 
Then, we optimize the parameters in stages with Adam, solely through the continuous k-space model \eqref{eq:ipg-kspace} (see Appendix~\ref{app:optimization} for the schedule and Table~\ref{tab:hyperparameters} for hyperparameter values). 
Appendix~\ref{app:stages} shows that the voxel-domain initialization and the stages each improve the reconstruction.

\paragraph{Efficient Fourier evaluation.} We evaluate the Gaussian mixture using fused CUDA kernels that stream over
primitive and $k$-space tiles without materializing the
$L\times M\times N_g$ interaction tensor. The fused backward pass computes
vector--Jacobian products with respect to the complex coefficient, center, and
covariance of each primitive; derivatives with respect to log-scale and
orientations are then propagated through the differentiable covariance parameterization.

\section{Experiments and Results}\label{sec:results}
\subsection{Experimental Setting}\label{sec:experimental_setting}
\paragraph{Simulation data}
We use 20 BrainWeb anatomies at $128^3$ resolution\citep{kwan1999mri}, reserving one subject exclusively for development and hyperparameter selection, and evaluating all reported cohort results on the remaining 19 subjects. 
Measurements are generated analytically at the non-Cartesian coordinates using a 15-channel Biot–Savart coil sensitivities~\citep{guerquin2012phantoms,ngo2016realistic}. 
We evaluate 256, 1024, and 4096 in-out radial spokes of 129 samples each (nominal acceleration factors (AFs) of 64, 16, and 4 relative to the $128^3$ Cartesian grid). 
Complex Gaussian noise is added to the multi-coil samples at 50 and 100~dB SNR, relative to their mean power (Appendix~\ref{app:evaluation_protocol}), so that the per-sample noise level, is the same for all spoke counts. 
Because radial sampling concentrates on the center of $k$-space, 50~dB on the radial samples corresponds to about 13~dB on the fully sampled Cartesian grid (Appendix~\ref{app:noise-model}), and matches empirical noise level measurements on our 3T system. 
The 100~dB setting is effectively noiseless and isolates undersampling errors: it is not a physically realistic noise level.

\begin{figure}[h!]
    \centering
    \includegraphics[width=\textwidth]{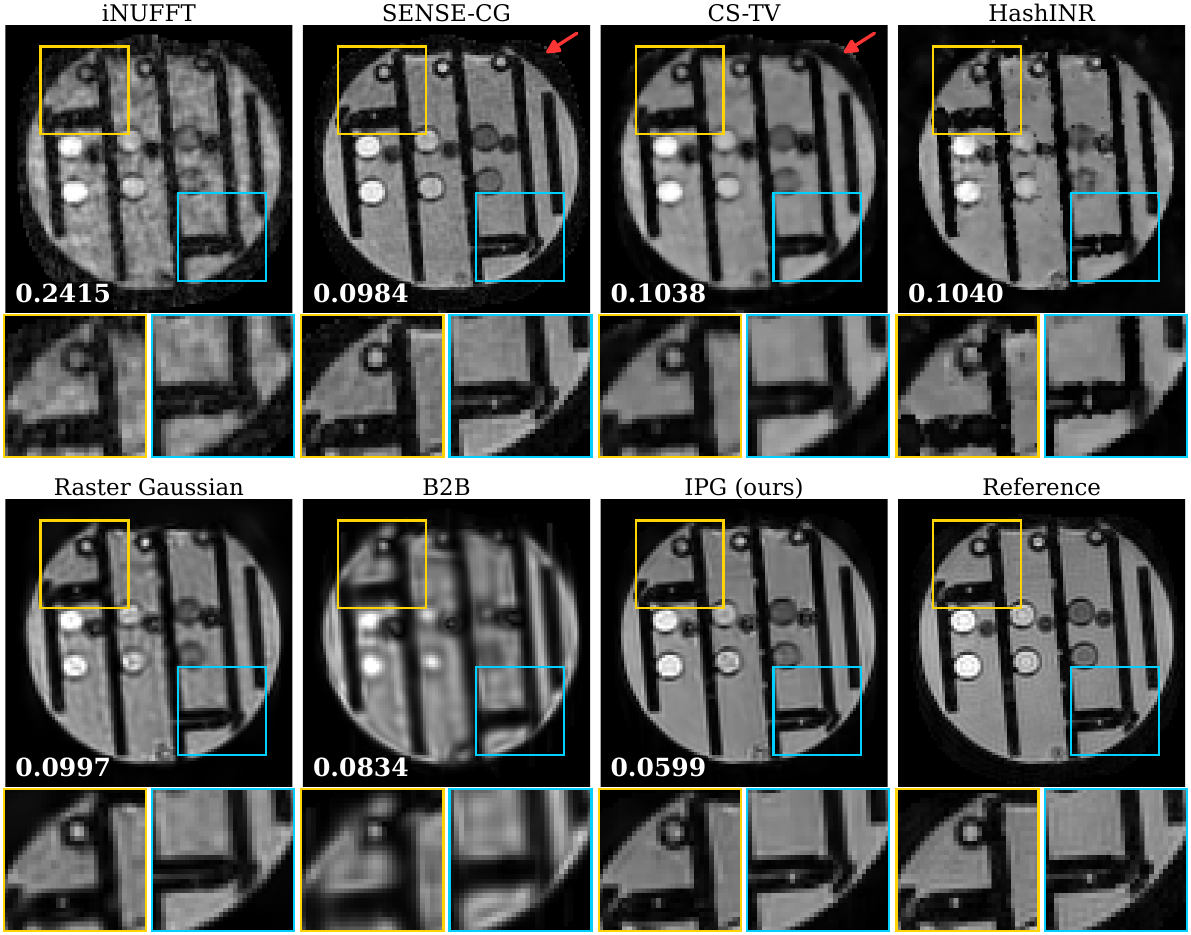}
    \caption{3T phantom reconstructions from 1024 radial spokes ($160^3$, 2-mm voxels).
    Each panel shows the central sagittal magnitude image and two matched ROIs below it.
    Red arrows indicate residual signal outside the phantom in SENSE--CG and CS--TV.
    Numbers report relative held-out $k$-space $\ell_1$ error,
    $\sum|\alpha y^{\mathrm{pred}}-y|/\sum|y|$, using one global complex
    least-squares scale and 3072 unused spokes; lower is better.
    The reference image is an iNUFFT reconstruction of an independent 22,940-spoke acquisition.}
    \label{fig:phantom3t_1024}
\end{figure}

\paragraph{Experimental 3T validation}
We scanned the NIST/ISMRM Phantom \citep{NIST2366} on a 3T MR system (Magnetom Cima.X, Siemens Healthcare) at 2-mm isotropic resolution (matrix size \(160^3\)) with a Siemens 20-channel head/neck Coil. 
The protocol consisted of two radial gradient-recalled echo (GRE) scans (TR/TE/FA: 50~ms/13~ms/$10^\circ$): A reference scan with 22940 radial spokes (19min7sec); then, a 4096-shot scan (3min24sec). 
From the 4096-spokes scan, we retrospectively selected 1024 uniformly distributed spokes for reconstruction (AF=22 compared to the reference), and kept the other 3072 for held-out evaluation. Coil sensitivity maps were estimated from the 1024 spokes with ESPiRIT~\citep{uecker2014espirit}. IPG gives the lowest held-out $k$-space error and, unlike SENSE--CG and CS--TV, no visible signal outside the phantom (Fig.~\ref{fig:phantom3t_1024}). Because this error is dominated by low frequencies and passes through each method's own coil model, we use it as a consistency check rather than an image-quality metric.

\paragraph{Baselines.}
We compare our results against density-compensated adjoint NUFFT (iNUFFT), SENSE--CG,
TV-regularized compressed sensing (CS--TV),  a multiresolution-hash implicit neural representation (HashINR, 
\citet{mueller2022instant,feng2025stinr}), a ``Raster Gaussian''
that extends 3DGSMR~\citep{peng2026gaussianmri} to non-Cartesian using NUFFT, with APG parameterization fixed number of primitives and IPG
s optimization schedule, and Back to Basis
(B2B, \citet{Singh2026_df1ab44d}) in its published form, which does not use spatial regularization(B2B represents coil images rather than a single object and an object-domain TV is therefore not part of its formulation). 
Trainable representation baselines are matched to \(\approx 96,000\) parameters (Appendix \ref{app:budgets} and Table \ref{tab:hyperparameters} for hyperparameter values).
We additionally report B2B with $8000$ primitives
($320{,}000$ parameters) to separate parameter-budget matching from
primitive-count matching.

\paragraph{Model selection and metrics.}
All tunable hyperparameters were selected using the development subject (s54) and then remained fixed for the 19 evaluation subjects.
For each subject and acquisition setup, all methods received identical trajectories and noise realizations.

All image-domain metrics use the same reference obtained by densely sampling the continuous phantom and averaging over the corresponding voxel volumes. Continuous reconstructions (INR, Gaussians) undergo the same processing.
Grid reconstructions retain their native grid.

Before evaluation, each complex reconstruction $\bm x$ is aligned to the reference $\bm x_{\mathrm{ref}}$ using one global complex scalar,
\begin{equation*}
    \alpha_x^\star = \argmin_{\alpha\in\C}
    \left\|\alpha\bm x-\bm x_{\mathrm{ref}}\right\|_2^2 =
    \frac{\bm x^{\mathsf{H}}\bm x_{\mathrm{ref}}}{\bm x^{\mathsf{H}}\bm x},
    \qquad \widetilde{\bm x} = \alpha_x^\star\bm x .
\end{equation*}
This removes only the global complex scale ambiguity.
PSNR uses the complex mean-squared error and the peak reference magnitude,
\begin{equation*}
    \operatorname{PSNR} = 10\log_{10}
    \frac{\left(\max_j|x_{\mathrm{ref},j}|\right)^2
    }{\frac{1}{N} \sum_{j=1}^{N}|\widetilde{x}_j-x_{\mathrm{ref},j}|^2}.
\end{equation*}
SSIM is computed in 3D between $|\widetilde{\bm x}|$ and $|\bm x_{\mathrm{ref}}|$, using the reference magnitude range as the data range.
Cohort values are reported as mean $\pm$ sample standard deviation over the 19 evaluation subjects, details on the experimental protocols are given in Appendix~\ref{app:evaluation_protocol}.

\subsection{Reconstruction Performance}\label{sec:reconstruction_results}

\begin{table}[hbt]

\caption{Reconstruction accuracy at 50 and 100 dB SNR for acceleration factors (AF) 64 and 16 with radial trajectories on simulation data. Values are mean $\pm$ standard deviation across the 19 evaluation subjects; higher values are better for both metrics. Best per condition in \textbf{bold}, second best \underline{underlined}. All non-IPG methods differ significantly from IPG (Holm-adjusted two-sided paired Wilcoxon, $p<0.01$). For each method, we report the number of parameters optimized to represent the complex-valued image; a fully parameterized image has \(2\times 128^3 = 4,194\times 10^3\) parameters.}
\label{tab:quantitative}

\centering
\newcommand{\val}[2]{#1\,{\tiny$\pm$#2}}          %
\newcommand{\bst}[2]{\textbf{#1}\,{\tiny$\pm$#2}} %
\newcommand{\snd}[2]{\underline{#1}\,{\tiny$\pm$#2}} %
\setlength{\tabcolsep}{1pt}
\renewcommand{\arraystretch}{1.15}
\footnotesize
\begin{tabular}{l @{} r @{\hspace{4pt}}cc@{\hspace{4pt}}cc @{\hspace{8pt}}cc @{\hspace{4pt}}cc @{\hspace{4pt}}cc}
  \toprule
  & & \multicolumn{4}{c}{SNR=50~dB} & \multicolumn{4}{c}{SNR=~100dB} \\
 \cmidrule(r{8pt}){3-6} \cmidrule{7-10}
                 &  params  & \multicolumn{2}{c}{AF-64} & \multicolumn{2}{c}{AF-16} & \multicolumn{2}{c}{AF-64} & \multicolumn{2}{c}{AF-16}                                                 \\

 \cmidrule(r{4pt}){3-4} \cmidrule(r{8pt}){5-6} \cmidrule(r{4pt}){7-8} \cmidrule{9-10}
Method           & \#    & PSNR              & SSIM             & PSNR              & SSIM             & PSNR              & SSIM             & PSNR              & SSIM             \\
\midrule                                                                                                                                                                     
iNUFFT           & --    & \val{17.21}{0.40} & \val{.147}{.007} & \val{18.09}{0.29} & \val{.178}{.009} & \val{17.22}{0.40} & \val{.148}{.007} & \val{18.14}{0.29} & \val{.179}{.009} \\
SENSE-CG         & 4194k    & \val{26.25}{0.79} & \val{.334}{.016} & \val{30.08}{0.56} & \val{.400}{.007} & \val{26.42}{0.81} & \val{.394}{.025} & \val{31.24}{0.62} & \val{.612}{.019} \\
CS-TV            & 4194k    & \val{28.38}{0.74} & \val{.598}{.025} & \val{32.69}{0.66} & \val{.902}{.011} & \val{28.66}{0.76} & \val{.691}{.027} & \val{32.98}{0.68} & \val{.949}{.009} \\
HashINR          & 92.16k & \val{28.51}{0.90} & \val{.619}{.057} & \val{31.12}{0.63} & \val{.930}{.010} & \val{28.62}{0.93} & \val{.636}{.063} & \val{31.29}{0.66} & \val{.939}{.009} \\
Raster Gauss.  & 96k   & \snd{33.32}{0.57} & \snd{.977}{.002} & \snd{36.42}{0.49} & \snd{.990}{.001} & \snd{34.10}{0.60} & \snd{.982}{.001} & \snd{37.19}{0.52} & \snd{.992}{.001} \\
B2B {\tiny ($N{=}2400$)} & 96k   & \val{28.85}{0.37} & \val{.950}{.002} & \val{34.46}{0.50} & \val{.985}{.001} & \val{29.51}{0.45} & \val{.956}{.002} & \val{34.59}{0.49} & \val{.986}{.001} \\
B2B {\tiny ($N{=}8000$)} & 320k  & \val{21.52}{0.15} & \val{.895}{.003} & \val{34.55}{0.32} & \val{.985}{.001} & \val{24.84}{0.19} & \val{.925}{.002} & \val{35.78}{0.40} & \val{.989}{.001} \\
\addlinespace                                                                                                                                                                          
IPG (ours)       & 96k   & \bst{34.03}{0.53} & \bst{.980}{.001} & \bst{37.43}{0.47} & \bst{.992}{.001} & \bst{35.10}{0.53} & \bst{.986}{.001} & \bst{38.35}{0.46} & \bst{.994}{.000} \\
\bottomrule
\end{tabular}
\end{table}

\paragraph{Cohort-level quantitative performance.} 
Table~\ref{tab:quantitative} summarizes reconstruction accuracy over the 19 evaluation subjects at 50 and 100-dB SNR with AF-16 and AF-64 using radial trajectories. 
The improvement over the parameter-matched raster Gaussian holds in every tested configuration: from $33.32\pm0.57$ to $34.03\pm0.53$ dB at AF-64 and 50-dB SNR and from $37.19\pm0.52$ to $38.35\pm0.46$ dB at AF-16 and 100dB SNR. 
The margin over the raster Gaussian, CS--TV and HashINR is smaller at 50 than at 100~dB. 
IPG also ranks first with 3D-cones trajectories (Appendix~\ref{app:spiral}). 
Appendix~\ref{app:scaling} reports the effect of the number of primitives and the time and memory of every method.

\begin{figure}[h]
    \centering
    \includegraphics[width=\textwidth]{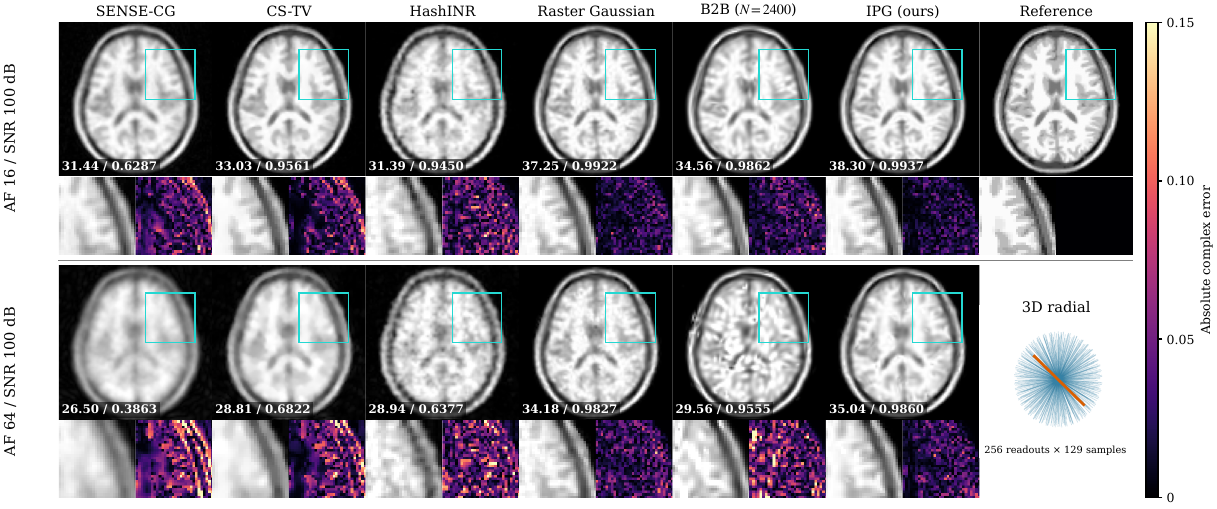}
    \caption{
    Qualitative reconstruction comparison for simulation subject s04 at $128^3$
    resolution and 100-dB SNR. From top to bottom, groups show radial sampling
    at AF-16 and AF-64, with 15 coils.
    Columns show SENSE--CG, CS--TV, HashINR, the rasterized Gaussian
    baseline, parameter-matched B2B ($N=2400$), the proposed IPG reconstruction, and the
    reference. All reconstruction panels share the display window, and color scales.
    Numeric annotations report full-volume PSNR/SSIM.
    }
    \label{fig:main_results}
\end{figure}

\paragraph{Qualitative reconstruction.}
Figure~\ref{fig:main_results} compares one held-out evaluation subject (s04)
at 100-dB SNR and AF-16 and AF-64. 
In the example shown, IPG demonstrates lower localized errors than the rasterized Gaussian and parameter-matched B2B reconstructions around narrow tissue boundaries and cortical structures, with the differences more apparent under AF-64 undersampling. Additional qualitative comparisons are provided in
Appendix~\ref{app:additional_subjects}.

\subsection{Component Analysis}\label{sec:ablations}
To validate the use of our proposed approach (IPG, Fourier CSM and MC-TV), we conducted the following ablation study, reported in Table~\ref{tab:ablations}. It complements the results from Table~\ref{tab:quantitative} (sharing the AF-16, 100-dB setup). 

From Table~\ref{tab:quantitative}, the raster Gaussian (APG, ESPIRiT maps, raster TV) reaches 37.19~dB; the analytical pipeline with the same APG amplitude, Fourier coil maps and MC-TV reaches 37.08~dB (Table~\ref{tab:ablations}); switching to IPG raises it to 38.35~dB. 

\paragraph{Fourier sensitivity representation.} 
Keeping the IPG object fixed, replacing the proposed $L=125$ Fourier Coil Sensitivity Maps (CSM) with a $K=64$ isotropic-Gaussian mixture~\citep{singh2024mrblob} decreases PSNR from $38.35$ to $31.08$ dB and SSIM from $0.994$ to $0.970$~(Table~\ref{tab:ablations}). 
A smaller parameter budget does not explain the difference: Fourier $L=125$ uses 250 real parameters per coil and attains a relative map error of $0.0358$, versus 384 parameters and an error of $0.0619$ for Gaussian (\(K=64\)), as detailed in Appendix~\ref{app:csm_parameterization} and Fig.~\ref{fig:csm_capacity_main}.

\begin{table}[hbt]
\centering
\caption{Single-factor component ablations over the 19 evaluation subjects. Object and coil parameterizations are evaluated at AF=16 and 100-dB SNR; spatial regularization at AF=64 and 50-dB SNR. Entries are mean $\pm$ sample standard deviation; Time is the total reconstruction time on one RTX 6000 Ada, including the sensitivity calibration and CG initialization.}
\label{tab:ablations}
\newcommand{\val}[2]{#1\,{\scriptsize$\pm$#2}}
\newcommand{\bst}[2]{\textbf{#1}\,{\scriptsize$\pm$#2}}
\setlength{\tabcolsep}{5pt}
\renewcommand{\arraystretch}{1.2}
\footnotesize
\begin{tabular}{@{}ll ccc@{}}
\toprule
Setting & Configuration & PSNR\,(dB)\,$\uparrow$ & SSIM\,$\uparrow$ & Time\,(s)\,$\downarrow$ \\
\midrule
\multirow{3}{*}{\shortstack[l]{AF-16\\100-dB SNR}}
 & APG + Fourier CSM           & \val{37.08}{.52} & \val{.992}{.001} & \val{1421}{04}  \\
 & IPG + Gaussian CSM          & \val{31.08}{.71} & \val{.970}{.002} & \val{3833}{21} \\
 & \textbf{IPG + Fourier CSM}  & \bst{38.35}{.46} & \bst{.994}{.000} & \bst{1385}{05}  \\
  \midrule
\multirow{3}{*}{\shortstack[l]{AF-64\\50-dB SNR}}
 & None                        & \val{31.78}{.50} & \val{.960}{.003} & \bst{\phantom{0}386}{02}   \\
 & Raster TV                   & \val{33.63}{.53} & \val{.978}{.001} & \val{1219}{06}  \\
 & \textbf{MC-TV}              & \bst{34.03}{.53} & \bst{.980}{.001} & \val{\phantom{0}429}{19}  \\
\bottomrule
\end{tabular}
\end{table}

\begin{figure}[bt]
    \centering
    \begin{subfigure}[t]{0.46\textwidth}
        \centering
        \includegraphics[height=4.1cm]{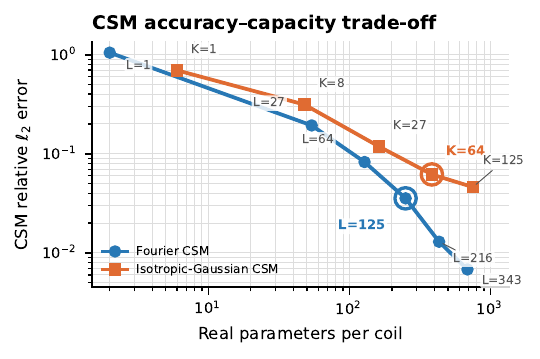}\vspace*{-0.5em}
        \caption{
        CSM approximation error vs parameters count.
        Rings mark the reconstruction operating points,
        Fourier $L=125$ and Gaussian $K=64$.
        }
        \label{fig:csm_capacity_main}
    \end{subfigure}\hfill
    \begin{subfigure}[t]{0.52\textwidth}
        \centering
        \includegraphics[height=4.1cm]{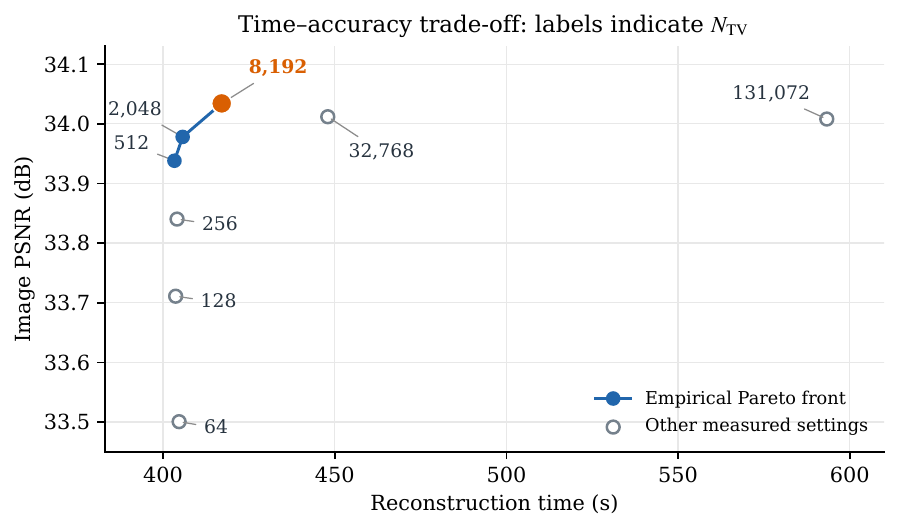}\vspace*{-0.5em}
        \caption{
        MC-TV time--accuracy trade-off (AF-64, 50-dB SNR). Labels give
        $N_{\mathrm{TV}}$; $N_{\mathrm{TV}}=8192$ is the selected setting.
        }
        \label{fig:tv_pareto}
    \end{subfigure}
    \caption{Component analysis of (a) the Fourier coil-sensitivity model and
    (b) the number of Monte Carlo TV samples.}
    \label{fig:component_analysis}
\end{figure}

\paragraph{Continuous regularization.} 
We compare no spatial regularization, rasterized finite-difference TV, and the proposed Monte Carlo TV at AF 64 and 50-dB SNR in Table \ref{tab:ablations}. 
MC-TV improves PSNR by +2.25dB over no regularization for 11\% extra time, whereas raster TV requires 216\% extra time for 1.85dB improvement. 
We further discuss the sensitivity to the number of Monte Carlo samples in Fig.~\ref{fig:tv_pareto}. 
The data term, the initialization and the staged schedule are ablated in Appendices~\ref{app:loss} and~\ref{app:stages}.

\section{Discussion}
\label{sec:discussion}
\paragraph{Infinite support.} Because Gaussian primitives have infinite support, the analytical forward model formally allows signal outside the reconstruction FOV; in the tested reconstructions, the resulting out-of-FOV leakage was shown to be negligible~(3.4e-7 to 8.9e-6 of the total energy in simulation, 8.1e-5 in phantom)
\paragraph{Scope of grid-free reconstruction.}
ESPIRiT sensitivity calibration and the CG reconstruction initialization and the evaluation operate on discrete grids. Once the Gaussian representation is initialized,  neither the multi-coil forward model, data
consistency, nor Monte Carlo TV requires rasterization; \emph{grid free}
refers to this optimization loop.
\paragraph{Beyond MRI.} 
The conditioning analysis in Section~\ref{sec:ipg-cond} depends on the acquisition through primitive-weighted spectral moments. 
This provides a framework for studying IPG in other Fourier-based inverse problems, e.g., parallel-beam tomography via the Fourier-slice theorem and radio interferometric imaging under a planar Fourier measurement model.
\paragraph{Summary.} 
We introduced a Fourier-dual Gaussian formulation for 3D non-Cartesian parallel MRI reconstruction. 
IPGs separate each primitive's integral from its covariance, Fourier coil-sensitivity modes turn spatial modulation into shifts of the same closed-form spectrum, and Monte Carlo TV regularizes without rasterization. 
Across the simulated conditions and experimental scan, the formulation achieves lower reconstruction error than the evaluated baselines.

\section*{Acknowledgments}
This work was supported by WP2 (Optimizing Workflows Efficiency) of the European Joint Virtual Lab on Artificial Intelligence, Data Analytics and Scalable Simulation (AIDAS), an initiative of FZJ and CEA. This work was performed using HPC resources from GENCI-IDRIS (Grant \mbox{2026-AD011017652}).

\section*{AI Use Statement}
AI tools were used to assist with implementation and to improve the clarity and presentation of the manuscript. 
All AI-assisted outputs were reviewed and supervised by the authors. 
The authors take full responsibility for the methods, results, interpretations, and content of the manuscript.

\bibliographystyle{plainnat}
\bibliography{references}

\clearpage
\appendix

\begin{center}
{\Large\bf APPENDIX}
\end{center}
\vspace{1em}

\section{Notation and Fourier Convention}
\label{app:notation}

We use spatial coordinates $\rv\in\R^3$ and spatial-frequency coordinates
$\kv\in\R^3$, with frequencies measured in cycles per spatial unit. Our Fourier
transform convention is
\begin{equation*}
    \widehat{\rho}(\kv)
    =
    \int_{\R^3}
    \rho(\rv)
    e^{-i2\pi\kv^{\top}\rv}
    \,\mathrm d\rv .
\end{equation*}

\begin{center}
\begin{tabular}{ll}
\toprule
Symbol & Meaning \\
\midrule
$\rv,\;\kv$ & image and spatial-frequency coordinates \\
$\rho,\;\widehat{\rho}$ & continuous complex object and its Fourier transform \\
$s_c,\;\beta_{c,\ell}$ & sensitivity of coil $c$ and its Fourier coefficient \\
$\kv_m,\;M$ & acquired non-Cartesian sample and number of samples \\
$\kv_\ell,\;L$ & sensitivity frequency and number of Fourier modes \\
$N_g,\;C$ & number of Gaussian primitives and coils \\
$\muv_n,\;\Sig_n$ & primitive center and covariance \\
$\widetilde{\qv}_n,\;\qv_n$ & trainable quaternion and its unit-normalized form \\
$\zeta_{d,n},\;\sigma_{d,n}$ &
log-scale parameter and constrained principal standard deviation \\
$Z_n=(2\pi)^{3/2}|\Sig_n|^{1/2}$ & Gaussian integral factor \\
$w_n$ & complex spatial integral of IPG primitive $n$ \\
$\Theta$ & trainable object parameters \\
$\bm B$ & matrix of Fourier sensitivity coefficients \\
$\Omega$ & continuous reconstruction domain \\
$N_{\mathrm{TV}}$ & number of Monte Carlo TV samples \\
\bottomrule
\end{tabular}
\end{center}

\section{Initialization and Optimization}
\label{app:optimization}

The reconstruction is initialized in three steps.

\paragraph{Image prior.} 
We first compute an early-stopped CG reconstruction from the measured $k$-space. 
This volume is used only to initialize the continuous representation and is not part of the subsequent forward model.

\paragraph{Geometry initialization.} 
Primitive centers are sampled with replacement according to the magnitude-normalized initialization volume and perturbed by sub-voxel jitter. 
All principal standard deviations are initialized to the common value $\sigma_0=1.3$ nominal voxels, and all orientations are initialized to the identity rotation.

\paragraph{Coefficient initialization.} 
For fixed initial geometry $\Gamma^{(0)} = \{\muv_n^{(0)},\bm\zeta_n^{(0)},\qv_n^{(0)}\}_{n=1}^{N_g}$, the multi-coil forward model is linear in $\bm w=(w_1,\ldots,w_{N_g})^{\top}$. 
Let $\bm A_{\Gamma^{(0)}}$ denote this linear operator evaluated on a subset of at most $2\times10^4$ acquired samples. We initialize
\begin{equation*}
    \bm w^{(0)}
    =
    \argmin_{\bm w}
    \left\|
        \bm A_{\Gamma^{(0)}}\bm w-\bm y
    \right\|_2^2
    +
    \lambda_w
    \bar\eta
    \|\bm w\|_2^2,
\end{equation*}
where
$\bm y$ stacks the selected multi-coil measurements and $
    \bar\eta
    =
    \frac{1}{N_g}
    \operatorname{tr}
    \left(
        \bm A_{\Gamma^{(0)}}^{H}
        \bm A_{\Gamma^{(0)}}
    \right)
$
scales the ridge relative to the Gram matrix.

After initialization, Adam is applied in three stages:
\begin{align}
    \text{S1:}\;& \{w_n\},\\
    \text{S2:}\;& \{w_n,\muv_n\},\\
    \text{S3:}\;& \{w_n,\muv_n,\bm\zeta_n,\widetilde{\qv}_n\}.
\end{align}
Each stage uses a separate optimizer and cosine learning-rate schedule. 
After each update, centers and log-scales are projected to their prescribed bounds, and quaternions are renormalized to unit norm. 
The APG ablation and the raster Gaussian use the same stages with $a_n$ in place of $w_n$.

\subsection{Ablation of initialization and staged optimization}
\label{app:stages}

We assess the contributions of voxel-domain initialization and staged optimization through three ablations of the pipeline described above: (i) replacing the voxel-derived Gaussian centers with uniformly sampled centers in the FOV, while retaining $k$-space ridge least-squares coefficient initialization; (ii) optimizing all Gaussian parameters jointly from the first iteration instead of progressively releasing coefficients, centers, and covariances; and (iii) removing both components. All configurations use the same optimization budget and are evaluated on 19 subjects at AF-16 under 50- and 100-dB SNR.

\begin{table}[t]
\centering
\caption{Voxel-domain initialization and staged optimization at AF-16. ``No voxel prior'':
Gaussian centers uniform in the FOV, weights by $k$-space ridge least squares (Gaussians from the
start). ``Single stage'': all parameters trained from the first update for the same total of
3{,}000 epochs. Entries are mean $\pm$ sample standard deviation over the 19 evaluation subjects. Best per condition in \textbf{bold}, second best \underline{underlined}. The PSNR of every ablated configuration differs significantly from the proposed pipeline (Holm-adjusted two-sided paired Wilcoxon, $p<0.01$).}
\label{tab:stages}
\newcommand{\val}[2]{#1\,{\scriptsize$\pm$#2}}
\newcommand{\bst}[2]{\textbf{#1}\,{\scriptsize$\pm$#2}}
\newcommand{\snd}[2]{\underline{#1}\,{\scriptsize$\pm$#2}}
\setlength{\tabcolsep}{5pt}
\renewcommand{\arraystretch}{1.2}
\footnotesize
\begin{tabular}{@{}ll cc@{}}
\toprule
Setting & Configuration & PSNR\,(dB)\,$\uparrow$ & SSIM\,$\uparrow$ \\
\midrule
\multirow{4}{*}{\shortstack[l]{AF-16\\100-dB SNR}} & \textbf{Voxel prior + staged (proposed)} & \bst{38.35}{.45} & \bst{.993}{.000} \\
 & Voxel prior, single stage & \snd{37.96}{.45} & \snd{.993}{.000} \\
 & No voxel prior, staged & \val{35.58}{.50} & \val{.972}{.002} \\
 & No voxel prior, single stage & \val{34.39}{.38} & \val{.962}{.003} \\
\midrule
\multirow{4}{*}{\shortstack[l]{AF-16\\50-dB SNR}} & \textbf{Voxel prior + staged (proposed)} & \bst{37.43}{.47} & \bst{.992}{.000} \\
 & Voxel prior, single stage & \snd{37.20}{.47} & \snd{.991}{.001} \\
 & No voxel prior, staged & \val{35.43}{.46} & \val{.980}{.001} \\
 & No voxel prior, single stage & \val{34.39}{.38} & \val{.970}{.002} \\
\bottomrule
\end{tabular}
\end{table}

Table~\ref{tab:stages} shows that both components improve reconstruction accuracy, with voxel-domain initialization having the larger effect. Removing it reduces PSNR by 2.0--2.8~dB, whereas replacing staged optimization with joint optimization reduces PSNR by 0.2--0.4~dB. Removing both leads to a 3.0--4.0~dB decrease. All differences are significant (Holm-adjusted paired Wilcoxon, $p<0.01$).

The voxel-domain reconstruction provides an approximate spatial distribution of the object, allowing Gaussian primitives to be initialized near the anatomical structures rather than uniformly across the FOV. Staged optimization further facilitates the non-convex $k$-space fit by estimating the coefficients with fixed geometry before progressively introducing the geometric parameters. The ablation confirms that spatially informed initialization accounts for most of the improvement, while staged optimization provides an additional benefit.

\section{Analytical Derivatives in k-space}\label{app:grads}
Suppressing the index $n$, we use Wirtinger derivatives for the complex
coefficient $w$ and ordinary derivatives for the real geometric parameters.
Vector derivatives are written as column vectors. Let: 
\begin{equation}
\label{eq:g}
    \hat{g}(\bm{k}) = \exp\left[
    -i2\pi \bm{k}^\top\bm{\mu}\right]\exp\left[
    -2\pi^2 \bm{k}^\top \bm{\Sigma}\bm{k}\right]
\end{equation}
With the coordinate: \(\bm{u}=2\pi\diag(\sigma)\bm{R}^\top\bm{k}\), \(s=\|\bm{u}\|^2_2\) 
\begin{equation}
    |\hat{g}(\bm{k})|^2 = \exp[- \bm{u}^\top\bm{u}] = \exp[-u^2]
\end{equation}
Below, $\bm E_{dd}=\bm e_d\bm e_d^\top$ and $\bm r_d(\bm q)$ is the $d$-th column of $\bm R(\bm q)$.
We have the following derivatives:
\begin{align}
\frac{\partial \hat{\phi}}{\partial w } &= \hat{g}(\bm{k}) \label{eq:phi-w}\\
\frac{\partial \hat{\phi}}{\partial \bm{\mu} } &= -i 2\pi  w \hat{g}(\bm{k}) \cdot \bm{k}\\
d\hat{\phi} &= -2\pi^2 w \hat{g}(\bm{k}) \bm{k}^\top(d\bm{\Sigma})\bm{k} 
\end{align}
Then to propagate in \(\bm{\Sigma}\) 
\begin{align}
\frac{\partial \bm{\Sigma}}{\partial \sigma_d} &= 2\bm{R}(\bm{q})\sigma_d\bm{E}_{dd}\bm{R}(\bm{q})^\top \\
\frac{\partial \sigma_d}{\partial \zeta_d} &= \sigma_d = e^{\zeta_d}\\
\frac{\partial \bm{\Sigma}}{\partial q_i} &= \frac{\partial \bm{R}}{\partial q_i} \diag(\bm{\sigma})^2\bm{R}^\top + \bm{R} \diag(\bm{\sigma})^2\frac{\partial \bm{R}}{\partial q_i}^\top\\
\frac{\partial\bm{\Sigma}}{\partial\widetilde{\bm{q}}} &= \frac{\partial\bm{\Sigma}}{\partial\bm{q}}\,\frac{\bm{I}-\bm{q}\bm{q}^\top}{\|\widetilde{\bm{q}}\|}
\end{align}
Chain rule:
\begin{align}
\frac{\partial \hat{\phi}}{\partial \sigma_d} &= -2\pi^2 w \hat{g}(\bm{k}) \bm{k}^\top\frac{\partial \bm{\Sigma}}{\partial \sigma_d} \bm{k} =
-4\pi^2 \sigma_d w \hat{g}(\bm{k}) (\bm{k}^\top \bm{r}_d(\bm{q}))^2\\
\frac{\partial \hat{\phi}}{\partial \zeta_d} &= -4\pi^2 \sigma_d^2 w \hat{g}(\bm{k}) (\bm{k}^\top \bm{r}_d(\bm{q}))^2\\
\frac{\partial \hat{\phi}}{\partial \bm{\zeta}} &= -4\pi^2  w \hat{g}(\bm{k}) (\diag(\bm{\sigma})\bm{R}^\top \bm{k})^{\circ2} = - w \hat{g}(\bm{k}) \bm{u}^{\circ 2} \label{eq:dphi-dzeta}
\end{align}
Here $\circ 2$ denotes elementwise squaring.

Finally, we also have the following gradient in image space, used for computing the Monte-Carlo TV:
\begin{equation}
    \nabla_{\rv}\rho_\Theta(\rv)
    =
    -\sum_{n=1}^{N_g}
    \phi_n(\rv)
    \Sig_n^{-1}
    (\rv-\muv_n).
    \label{eq:grad-phi-r}
\end{equation}

\subsection{Derivatives of APG in k-space}
For APG (\(\psi\)) we also have:
\begin{equation*}
    w(a,\bm{\zeta}) = aZ = a (2\pi)^{\frac{3}{2}} |\Sigma|^{\frac{1}{2}} =    
a (2\pi)^{\frac{3}{2}} \exp(\bm{1}^\top \bm{\zeta})
\end{equation*}

Which gives the following reparametrization
\begin{equation}
  \label{eq:psi-phi}
  \hat{\psi}(a,\bm{\zeta},\bm{\mu},\bm{q}) = \hat{\phi}(w(a,\bm{\zeta}), \bm{\zeta}, \bm{\mu}, \bm{q})
\end{equation}
which admits the following derivatives:
\begin{align}
\frac{\partial w}{\partial a} &= Z =  (2\pi)^{\frac{3}{2}} \exp(\bm{1}^\top \bm{\zeta})\\
\frac{\partial w}{\partial \bm{\zeta}} &= a (2\pi)^{\frac{3}{2}}\exp(\bm{1}^\top\bm{\zeta}) \bm{1} = w\bm{1}
\end{align}
Following \eqref{eq:psi-phi} we have
\begin{align}
\frac{\partial \hat{\psi}}{\partial \bm{\mu}} &= \frac{\partial \hat{\phi}}{\partial \bm{\mu}}, \quad  
\frac{\partial \hat{\psi}}{\partial \bm{q}} = \frac{\partial \hat{\phi}}{\partial \bm{q}}, \quad  \\
\frac{\partial \hat{\psi}}{\partial a} &= \frac{\partial w}{\partial a} \frac{\partial \hat{\phi}}{\partial w}
                                            = Z \hat{g} \label{eq:psi-a}\\
\frac{\partial \hat{\psi}}{\partial \bm{\zeta}} &= \frac{\partial w}{\partial \bm{\zeta}} \frac{\partial \hat{\phi}}{\partial w} + \frac{\partial \hat{\phi}}{\partial \bm{\zeta}}
                                                      = w \hat{g}(\bm{k}) (\bm{1} - \bm{u}^{\circ 2}) \label{eq:dpsi-dzeta}
\end{align}

\section{Conditioning of amplitude- and integral-parameterized Gaussians}
\label{app:conditioning}

APG and IPG describe the same images; they differ only in the trainable amplitude, the peak value, $a$ or the integral $w=aZ$. 
We quantify how this choice couples a primitive's energy to its scale in the data-consistency loss, and how the coupling depends on the sampling trajectory.

\subsection{Setting}
\label{app:cond-setting}

We consider a single coil and the unweighted loss $\ell(\theta)=\frac12\sum_m|y_m-\widehat\rho_\theta(\kv_m)|^2$, the negative log-likelihood under i.i.d.\ Gaussian noise. 
With the Fourier coil model of Eq.~\eqref{eq:csm}, the analysis carries over when each sensitivity is approximately constant over a primitive's support. We then make the following assumptions:
\begin{enumerate}
\item[(A1)] \emph{Isotropic primitive}, $\Sig=\sigma^2\bm{I}$ with
$\sigma=e^\zeta$, so that $Z=(2\pi)^{3/2}e^{3\zeta}$; this is the state of all
primitives when the scales are released (stage S3, $\sigma_0=1.3$ voxels).
\item[(A2)] \emph{Single primitive}: couplings between primitives are neglected.
\item[(A3)] \emph{Gauss--Newton}: $\bm{H}=\operatorname{Re}(\bm{J}^{\mathsf{H}}\!\bm{J})$ approximates the Hessian of $\ell$ (small residuals).
\end{enumerate}

The adaptive Huber loss of Eq.~\eqref{eq:loss-huber} is \emph{not} equivalent to $\ell$, as $\delta$ tracks the median residual, a fixed fraction of residuals (half if $\alpha_{\mathrm H}=1$) stays in the linear regime at any residual scale. 
Its Gauss--Newton matrix is $\operatorname{Re}(\bm J^{\mathsf{H}}\bm W\bm J)$ with $W_m=\min(1,\delta/|r_m|)$, and all results below hold with the weights $\nu_m\propto W_m e^{-s_m}$. 
Table~\ref{tab:cond}, computed with $W_m=1$, carries over when the weights are uncorrelated with $\|\kv_m\|$, as for noise-dominated residuals.

We further discuss Assumptions (A1) and (A2) in Appendix~\ref{app:cond-beyond}.

\paragraph{Jacobian.} 
Under (A1) both models have spectrum $\widehat\phi=w\,\widehat g$ with $\widehat g(\kv)=e^{-i2\pi\kv^\top\muv}e^{-s/2}$ and $s=(2\pi\sigma\|\kv\|)^2$. 
Changing the scale at fixed trainable amplitude changes the energy by $\gamma:=\partial\log w/\partial\zeta$, equal to $0$ for IPG and $3$ for APG. Writing the amplitude in polar form (log-magnitude $\omega$, phase $\varphi$) and dropping constant factors, which do not affect the diagonally scaled condition numbers used below, the Jacobian columns are
\begin{equation}
  \partial_\omega\widehat\phi = w\widehat g,\qquad
  \partial_\varphi\widehat\phi = iw\widehat g,\qquad
  \partial_\zeta\widehat\phi = w(\gamma-s)\widehat g,\qquad
  \partial_{\muv}\widehat\phi = -i2\pi\kv\,w\widehat g ,
  \label{eq:cond-jac}
\end{equation}
consistent with Eqs.~\eqref{eq:dphi-dzeta} and \eqref{eq:dpsi-dzeta}. All
curvature entries are averages under the probability measure
$\nu_m\propto e^{-s_m}$, i.e.\ the acquired samples weighted by the primitive's
own spectral envelope.

\subsection{Energy--scale coupling}
\label{app:cond-block}

\begin{proposition}[Block structure]
\label{prop:block}
Under (A1)--(A3), with parameters ordered as $(\omega,\varphi,\zeta,\muv)$,
\begin{equation}
  \bm{H}\propto
  \begin{pmatrix}
    1 & 0 & \mathbb{E}_\nu[\gamma-s] & 0 \\
    0 & 1 & 0 & -2\pi\,\mathbb{E}_\nu[\kv]^\top \\
    \mathbb{E}_\nu[\gamma-s] & 0 & \mathbb{E}_\nu[(\gamma-s)^2] & \bm{0}^\top \\
    0 & -2\pi\,\mathbb{E}_\nu[\kv] & \bm{0} &
      4\pi^2\,\mathbb{E}_\nu[\kv\kv^\top]
  \end{pmatrix}.
\end{equation}
For centro-symmetric sampling ($\mathbb{E}_\nu[\kv]=0$: Cartesian, radial, cones), the only coupling is between energy $\omega$ and scale $\zeta$.
\end{proposition}
\begin{proof}
Each entry is $\operatorname{Re}\sum_m\overline{J_{mp}}J_{mq}$ with the columns
\eqref{eq:cond-jac}. The $(\zeta,\muv)$, $(\varphi,\zeta)$ and
$(\omega,\muv)$ products are purely imaginary, e.g.\
$\overline{w(\gamma-s)\widehat g}\,(-i2\pi\kv\,w\widehat g)=-i2\pi|w|^2(\gamma-s)e^{-s}\kv$.
\end{proof}

\begin{lemma}
\label{lem:jacobi}
For a $2\times2$ SPD matrix $\bm{A}$,
\begin{equation}
\kappa^\star(\bm{A}):=\min_{\bm{D}\text{ diag}>0}\kappa(\bm{DAD})
=(1+|c|)/(1-|c|) \quad c=A_{12}/\sqrt{A_{11}A_{22}}
\end{equation}
attained by Jacobi scaling \(D=\operatorname{diag}(\bm{A})^{-1/2}\).
\end{lemma}
\begin{proof} %
Directly: Jacobi scaling gives eigenvalues $1\pm|c|$; $\operatorname{tr}^2/\det=\kappa+2+\kappa^{-1}$ increases with $\kappa$, $\det(\bm{DAD})=d_1^2d_2^2\det\bm{A}$, and at fixed $d_1^2d_2^2$ the trace is minimal iff $d_1^2A_{11}=d_2^2A_{22}$.
\end{proof}

\begin{proposition}[Energy--scale conditioning]
\label{prop:coupling}
Under (A1)--(A3), let
$t=(\gamma-\mathbb{E}_\nu[s])/\sqrt{\operatorname{Var}_\nu[s]}$. The
$\{\omega,\zeta\}$ block has correlation $c=t/\sqrt{1+t^2}$ and
\begin{equation}
  \kappa^\star=\bigl(|t|+\sqrt{1+t^2}\bigr)^2,\qquad
  t_{\mathrm{IPG}}=\frac{-\mathbb{E}_\nu[s]}{\sqrt{\operatorname{Var}_\nu[s]}},\quad
  t_{\mathrm{APG}}=\frac{3-\mathbb{E}_\nu[s]}{\sqrt{\operatorname{Var}_\nu[s]}} .
  \label{eq:kstar-closed}
\end{equation}
Hence IPG is better conditioned than APG if and only if
$\mathbb{E}_\nu[s]\le3/2$.
\end{proposition}
\begin{proof}
By Proposition~\ref{prop:block},
$c=\mathbb{E}_\nu[\gamma-s]/\sqrt{\operatorname{Var}_\nu[s]+(\gamma-\mathbb{E}_\nu[s])^2}$;
Lemma~\ref{lem:jacobi} and $(\sqrt{1+t^2}+|t|)(\sqrt{1+t^2}-|t|)=1$ give
\eqref{eq:kstar-closed}. $\kappa^\star$ increases with $|t|$, so the comparison
reduces to $\mathbb{E}_\nu[s]\le3-\mathbb{E}_\nu[s]$.
\end{proof}

\paragraph{Relation to the optimizer and schedule.} 
$\kappa^\star$ is the best condition number reachable by \emph{any} diagonal preconditioner. 
Adam's preconditioner is diagonal, so $\kappa^\star$ is a floor for it rather than a prediction of its behavior; near a noise-dominated optimum Adam behaves closer to a $\operatorname{diag}(\bm H)^{1/2}$ scaling. 
The stages of Appendix~\ref{app:optimization} must be distinguished. 
In S1--S2 the scales are frozen, and APG and IPG differ only by the per-primitive rescaling $w=aZ_n$, with a common $Z_0=(2\pi)^{3/2}\sigma_0^3\approx35$ (voxel units) at initialization; this leaves $\kappa^\star$ unchanged, so any difference in these stages comes from the effective step size ($Z_0$ times the APG coefficient learning rate, in $w$ units). 
Only in S3, when the scales are trained, is the change of variables $(a,\zeta)\mapsto(w,\zeta)$ a shear, whose coupling no per-parameter step size can remove.

\paragraph{Density compensation.} 
Weighting the data term to equalize the sampling density (effective $p=0$) makes APG and IPG equivalent in Table~\ref{tab:cond} ($\kappa^\star=7.9$), but also reduces the long-range $1/\|\bm r\|$ coupling between primitives discussed in Appendix~\ref{app:cond-beyond}, which motivates $k$-space preconditioning for non-Cartesian MRI~\citep{ong2020kspaceprecond}. 
It also changes the effective problem being solved, and can make the reconstruction highly sensitive to high frequency noise. 
We therefore use no density compensation.

\subsection{Dependence on the sampling density}\label{app:cond-density}
$\kappa^\star$ depends on the trajectory only through the first two moments of $s$ under $\nu$.

\begin{proposition}[Closed form for conditioning number]
\label{prop:density}
If the samples have radial density
$\varrho(\kv)\propto\|\kv\|^{-p}$ on $\|\kv\|\le k_{\max}$, then:
\begin{enumerate}
\item The law of $s$ under the measure $\nu$ is a Gamma law of shape $q=(3-p)/2$ truncated to $[0,T]$ with $T=4\pi^2\sigma^2 k_{\max}^2 = \pi^2\sigma_{\mathrm{vox}}^2$, for $k_{\max}$ at the Nyquist limit and $\sigma_{\mathrm{vox}}$ the scale in voxel unit. 
\item  $\mathbb{E}_\nu[s]<q\le3/2$ for every $p\ge0$, so IPG is never worse than APG. 
\item When the primitive envelope is well contained in the sampled frequencies (\(T \to \infty\)), 
\begin{equation}
  \kappa^\star_{\mathrm{IPG}}\to\bigl(\sqrt q+\sqrt{1+q}\bigr)^2,\qquad
  \kappa^\star_{\mathrm{APG}}\to\Bigl(\tfrac{3-q}{\sqrt q}+\sqrt{1+\tfrac{(3-q)^2}{q}}\Bigr)^2 .
  \label{eq:kstar-limit}
\end{equation}
\end{enumerate}
\end{proposition}
\begin{proof}[Proof outline] In 3D the density $\|\kv\|^{-p}$ and the volume element $\|\kv\|^2\,\mathrm d\|\kv\|$ give $u=2\pi\sigma\|\kv\|$ the density $\propto u^{2-p}$ on $[0,\sqrt T]$; with $s=u^2$ this becomes $\propto s^{(1-p)/2}$, and weighting by $e^{-s}$ gives a Gamma$(q,1)$ law truncated to $[0,T]$, integrable for $p<3$. 
Truncation lowers the mean, so $\mathbb E_\nu[s]<q\le3/2$ for $p\ge0$, and Proposition~\ref{prop:coupling} gives item 2. 
Item 3 follows from $\mathbb E[s]=\operatorname{Var}[s]=q$ for the untruncated law.
\end{proof}

The two coincide for uniform sampling ($p=0$): the advantage of IPG comes from the concentration of samples at low frequencies. 
Table~\ref{tab:cond} reports this continuous model with a ball-shaped sampled band. 
For 3D radial sampling every spoke has the same $\|\kv\|$ profile, so the discrete trajectory gives the same values, independently of the number of spokes. 
For the trajectories used in our experiments, APG's magnitude--scale coupling is an order of magnitude worse than IPG's.

\subsection{Beyond (A1) and (A2)}\label{app:cond-beyond}
\paragraph{Anisotropic primitives.} 
At the isotropic state the orientation columns vanish, and with three log-scales the energy--scale block is $4\times4$. 
If $\nu$ is invariant under permutations of the axes, an optimal diagonal scaling can be taken permutation invariant, and in the basis $\{\omega,(\zeta_x+\zeta_y+\zeta_z)/\sqrt3,\text{two shape directions}\}$ the block splits into the $2\times2$ block of Proposition~\ref{prop:coupling} and a shape block that is uncoupled from $\omega$ and identical for APG and IPG. 
The values of Table~\ref{tab:cond} therefore carry over (radial, $\sigma_0$: $3.7$ and $52.0$). 
Away from isotropy the orientation couples to the scales and no closed form is available; Jacobi scaling remains within a factor $n$ of optimal \citep[Thm.~4.1]{vandersluis1969}.

\paragraph{Several primitives.} 
Split the full Gauss--Newton matrix as $\bm{H}=\bm{B}+\bm{O}$, with $\bm{B}$ the per-primitive diagonal blocks and $\bm{O}$ the blocks between different primitives. 
Let $\bm{D}=\operatorname{diag}(\bm{H})^{-1/2}$, $c_{\max}=\max_n|c_n|$ and $\eta=\|\bm{DOD}\|_2$. For sampling symmetric under each reflection $k_d\mapsto-k_d$,
\begin{equation}
  \max_n\frac{1+|c_n|}{1-|c_n|}\;\le\;\kappa^\star(\bm{H})\;\le\;
  \frac{1+c_{\max}+\eta}{1-c_{\max}-\eta}\quad(c_{\max}+\eta<1).
  \label{eq:multi}
\end{equation} The lower bound follows from Cauchy interlacing, since each $\{\omega_n,\zeta_n\}$ block is a principal submatrix of $\bm{D}'\bm{H}\bm{D}'$ for any diagonal $\bm{D}'$. 
The upper bound follows from Weyl's inequality, since $\bm{DBD}$ has eigenvalues $1\pm|c_n|$ and $1$. 
Thus the single-primitive value is a floor for the full problem under any diagonal preconditioner: at initialization, APG cannot be brought below $52$ on our trajectories. 
It is accurate when the normalized coupling between primitives satisfies~$\eta\ll1-c_{\max}$, a tolerance of $0.42$ for IPG against $0.04$ for APG. 
For unweighted radial sampling the point-spread function decays only as $1/\|\rv\|$, so $\eta$ can be large; this long-range coupling comes from the acquisition and affects both parameterizations. 
Applying the same interlacing argument to the $\{\omega_i,\omega_j\}$ block of two nearby primitives gives $\kappa^\star(\bm H)\ge(1+|c_{ij}|)/(1-|c_{ij}|)$, with $c_{ij}$ the correlation of their spectra under the sampling weights. 
At fixed scale the $\omega$-columns of APG and IPG coincide, so this floor is the same for both and, for close primitives under radial sampling, can exceed the single-primitive values.

\begin{figure}[t]
    \centering
    \includegraphics[width=0.94\textwidth]
    {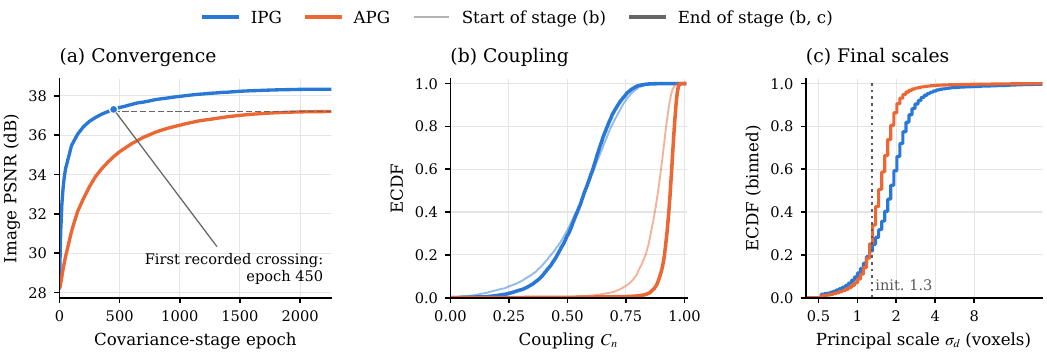}
    \caption{ Coupling and scale adaptation during covariance-stage optimization on subject s06 at $128^3$ resolution, 1024 radial spokes, 15 coils, 100-dB SNR, and $N_g=8000$. 
(a) Image PSNR versus covariance-stage epoch; the marker indicates the first recorded IPG snapshot reaching the final APG PSNR. 
(b) Empirical cumulative distribution functions (ECDFs) of the amplitude--scale gradient alignment (Appendix \ref{app:sigma_trace}) each arm's training coordinates: the fraction of primitives with $C_n\leq x$, at the start (thin) and end (thick) of the stage. 
(c) Final scale ECDFs estimated from the archived histograms: the fraction of the $24000$ principal axes with $\sigma_d\leq x$. 
The scale axis is logarithmic; the dotted line marks the common $1.3$-voxel initialization. 
All panels use the same training replays. }
    \label{fig:sigma_learning}
\end{figure}

\subsection{In practice: training dynamics and reconstruction quality}
\label{app:sigma_trace}

We next track coupling and scale adaptation during covariance-stage optimization on subject s06. 
The APG and IPG replays start from shared isotropic geometry, with all $8000$ primitives initialized at a principal scale of $1.3$ voxels, and follow the best learning rates selected above. 
Coupling is evaluated along each arm's own optimization trajectory, while scale histograms collect all $24000$ principal axes.

For each primitive with coefficient $x_n$ ($a_n$ for APG, $w_n$ for IPG), let $u_{nb}$ and $v_{nb}$ be the derivatives of the minibatch Huber data loss $\mathcal L_b$ along a log-dilation of $x_n$ and along an isotropic log-dilation of its three scales. We report the uncentered gradient alignment 
\begin{equation}
C_n=|\sum_b u_{nb}v_{nb}|/\sqrt{\sum_b u_{nb}^2\sum_b v_{nb}^2}
\end{equation}
over $B=32$ minibatches of $10\%$ of the samples. $C_n$ generalizes the Gauss--Newton correlation $c$ of Proposition~\ref{prop:coupling}: it includes all coils, the Huber weights and the other primitives, which is why its initial distribution is broad although all primitives start isotropic.

Figure~\ref{fig:sigma_learning}(a) shows the image-PSNR trajectories. 
The coupling distributions at the start and end of the stage are shown in Figure~\ref{fig:sigma_learning}(b), with lower coupling for IPG. 
IPG also develops a wider final scale distribution, particularly toward larger scales (Figure~\ref{fig:sigma_learning}(c)). 
These observations connect the amplitude--scale coupling difference to the behavior observed during reconstruction. 

\begin{figure}[t]
    \centering
    \includegraphics[width=0.72\textwidth]
    {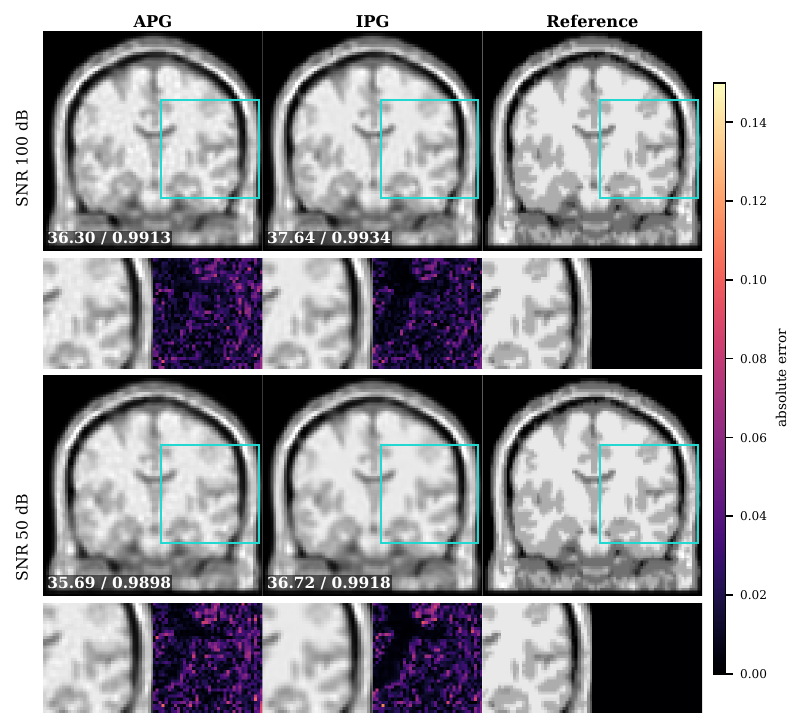}
    \caption{
    APG and IPG reconstructions for held-out subject s06 at 1024 radial
    spokes and 100-dB SNR (top) or 50-dB SNR (bottom).
    Columns show APG, IPG, and the reference. Central $x$--$z$ slices,
    ROI details, and absolute complex-error maps use matched locations
    and display scales. Numeric annotations report full-volume PSNR/SSIM.
    }
    \label{fig:ablation_parameterization}
\end{figure}

Figure~\ref{fig:ablation_parameterization} complements the cohort-level results in Table~\ref{tab:ablations} with reconstructions of held-out subject s06 at two noise levels. 
With the same number of primitives, covariance parameterization, Fourier sensitivities, prior, and optimization schedule, IPG yields lower errors in the displayed ROIs and higher full-volume PSNR/SSIM under both conditions.

\subsection{Sensitivity to learning rates}
\label{app:learning-rates}

We compare both parameterizations on the same nine-setting learning-rate grid. 
The base rates for complex coefficients, centers, log-scales, and quaternions are $(3\times10^{-3},10^{-3},3\times10^{-3},3\times10^{-3})$. 
In addition to the base setting, we test coefficient-only multipliers $\{1/3,3,10\}$, log-scale-only multipliers $\{1/3,3\}$, and joint multipliers $\{1/3,3,10\}$ for all parameter groups. 
Final PSNR is U-shaped for both arms.

Each diagnostic run uses the same cached prior, analytical forward model, TV weight ($0.0879$), and stage-wise cosine schedule: 280 coefficient-only updates, 460 coefficient-and-center updates, and 2260 updates of all parameters. 
IPG achieves higher image PSNR in all nine paired settings and a higher best-observed PSNR when each parameterization is selected separately within this grid. 

\section{Evaluation Protocol and Baseline Configuration}
\label{app:evaluation_protocol}

\subsection{Development and evaluation split}

Of the 20 BrainWeb anatomies, subject s54 is designated as the development subject. 
All tunable hyperparameters, regularization strengths, and optimization schedules are selected on this subject and then fixed before evaluation on the remaining 19 anatomies. 
The development subject is excluded from all cohort statistics and statistical comparisons.
\subsection{Simulation and acquisition protocol}

All methods are evaluated using identical trajectories and noise realizations for each subject and acquisition condition. 
Each $128^3$ anatomy is sampled with a 15-coil array using 3D radial trajectories with 129 samples per spoke, at nominal acceleration factors of 64, 16, and 4.

Data generation follows the analytical phantom framework of \citet{guerquin2012phantoms,ngo2016realistic}. 
Each BrainWeb anatomy is converted into a continuous-domain phantom by extracting polygonal intensity-level contours from axial slices and linearly interpolating between the resulting contour-defined layers, following \citet{ngo2016realistic}. 
This construction defines the object at arbitrary spatial coordinates and provides an analytical Fourier representation of the piecewise geometric model.

Coil sensitivities are generated from the Biot--Savart fields of 15 circular loops \citep{guerquin2012phantoms}. 
Each loop has radius $0.55$ and is oriented toward the FOV center. 
Loop centers follow a Fibonacci distribution on a sphere of radius $2.0$, with independent uniform perturbations in $[-0.04,0.04]$ along each coordinate. 
All lengths are expressed in units of the FOV half-width. 
A polynomial expansion is fitted to the resulting Biot--Savart fields for analytical data generation.

The multi-coil measurements are then evaluated from the analytical object and sensitivity representations without rasterizing their product. 
The simulation sensitivities are used only for data generation and are not provided to any reconstruction method.

\subsection{Noise model}
\label{app:noise-model}
Let $y^{\mathrm{clean}}_{c,m}$ denote the clean acquired $k$-space samples and
define their mean power by
\begin{equation*}
    P_y
    =
    \frac{1}{CM}
    \sum_{c=1}^{C}
    \sum_{m=1}^{M}
    \left|
        y^{\mathrm{clean}}_{c,m}
    \right|^2 .
\end{equation*}
We add circular complex Gaussian noise
\begin{equation*}
    \varepsilon_{c,m}
    =
    \sigma
    \left(
        \eta^{\mathrm R}_{c,m}
        +
        i\eta^{\mathrm I}_{c,m}
    \right),
    \qquad
    \eta^{\mathrm R}_{c,m},
    \eta^{\mathrm I}_{c,m}
    \overset{\mathrm{i.i.d.}}{\sim}
    \mathcal N(0,1),
\end{equation*}
with
\begin{equation*}
    \sigma^2
    =
    \frac{P_y}
    {2\,10^{\mathrm{SNR}_{\mathrm{dB}}/10}} .
\end{equation*}
Since
$\mathbb E|\varepsilon_{c,m}|^2=2\sigma^2$, this corresponds to
\begin{equation*}
    \mathrm{SNR}_{\mathrm{dB}}
    =
    10\log_{10}
    \frac{P_y}
         {\mathbb E|\varepsilon_{c,m}|^2}.
\end{equation*}
A single noise variance is used across all coils and trajectory locations.
The reported SNR is therefore a global average over the acquired multi-coil
$k$-space samples rather than a pointwise $k$-space SNR.

\paragraph{Cartesian-equivalent SNR.}
Let $P_{\mathrm{rad}}=P_y$ be the mean clean power on the radial trajectory and $P_{\mathrm{Cart}}$ the mean clean power, for the same object and coils, over a fully sampled $128^3$ Cartesian grid of the same FOV. For the same per-sample noise variance $\mathbb E|\varepsilon_{c,m}|^2=P_{\mathrm{rad}}\,10^{-\mathrm{SNR}_{\mathrm{dB}}/10}$,
\begin{equation*}
    \mathrm{SNR}^{\mathrm{Cart}}_{\mathrm{dB}}
    =10\log_{10}\frac{P_{\mathrm{Cart}}}{\mathbb E|\varepsilon_{c,m}|^2}
    =\mathrm{SNR}_{\mathrm{dB}}-10\log_{10}\frac{P_{\mathrm{rad}}}{P_{\mathrm{Cart}}},
    \qquad
    P_{\mathrm{Cart}}=\frac1C\sum_{c=1}^{C}\sum_{j=1}^{N}\bigl|s_c(\rv_j)\rho(\rv_j)\bigr|^2 ,
\end{equation*}
where the expression of $P_{\mathrm{Cart}}$ follows from Parseval's identity for the unnormalized DFT, with the voxel volume absorbed in $\rho$. Every spoke crosses the low-frequency lobe that carries most of the object's power, so the fraction of radial samples in this lobe scales as $N^{-1/3}$, versus $N^{-1}$ on the Cartesian grid. For our phantoms $P_{\mathrm{rad}}/P_{\mathrm{Cart}}\approx37$~dB, independently of the number of spokes since every spoke has the same $\|\kv\|$ profile, which gives $\mathrm{SNR}^{\mathrm{Cart}}\approx13$~dB at $\mathrm{SNR}=50$~dB.

\subsection{Parameter budgets}
\label{app:budgets}

The IPG and raster-Gaussian models use $8000$ primitives. 
Each primitive has three center parameters, three log-scales, four quaternion parameters, and one complex coefficient, giving $8000\times(3+3+4+2) = 96{,}000 $ real trainable parameters.

HashINR uses a six-level hash-grid encoding with two features per level, a maximum table size of $2^{13}$ entries per level, base resolution 16, and per-level scale 1.35, followed by a two-hidden-layer, width-32 ReLU MLP with two real outputs; this configuration contains $92{,}160$ trainable real parameters. 
In B2B, each primitive contains ten shared geometric parameters and one complex coefficient for each of the $C=15$ coils, giving $ 10+2C=40 $ real parameters per primitive. 
The parameter-matched B2B configuration therefore uses $2400\times40=96{,}000$ parameters, whereas the primitive-count-matched configuration uses $8000\times40=320{,}000$.

\subsection{Reconstruction hyperparameters}

Table~\ref{tab:hyperparameters} lists the configurations used for the reported comparisons. 
IPG and raster Gaussian first optimize coefficients, then add centers, and finally add scales and rotations. 
Their initial scale is 1.3 voxels, with scale bounds $[0.512,25.6]$ voxels. 
The learned representations use an adaptive Huber data loss whose threshold is \(\alpha_H=1\) times the median residual magnitude as described in Eq. 
\ref{eq:loss-huber}. 
The APG and Gaussian-CSM ablations retain the IPG reconstruction settings, changing only the object coefficient convention or the sensitivity model ($K=64$), respectively. 
Methods requiring explicit sensitivity maps use the same separately calibrated ESPIRiT estimates.

\begin{table}[H]
\centering
\caption{Reconstruction hyperparameters. Settings are fixed after development on s54.
Learning rates are initial values; iterative neural and Gaussian fits use Adam
with cosine decay during each reconstruction stage. TV weights refer to each
method's implemented loss normalization.}
\label{tab:hyperparameters}
\small
\setlength{\tabcolsep}{4pt}
\renewcommand{\arraystretch}{1.12}
\begin{tabular}{@{}p{0.17\linewidth}p{0.79\linewidth}@{}}
\toprule
Method & Configuration \\
\midrule
iNUFFT & Density-compensated adjoint NUFFT; no iterative optimization. \\
SENSE--CG & For radial AF $(64,16,4)$,
iteration counts are $(200,100,100)$ at 50-dB SNR and $(800,600,200)$ at
100-dB SNR. \\
CS--TV & 400 FISTA iterations; 20 Chambolle iterations per proximal step;
SENSE--CG initialization. Relative TV weight:
$(0.005,0.001,0.0002)$ for AF $(64,16,4)$. \\
HashINR & Six hash-grid levels, two features per level, table size at most
$2^{13}$, base resolution 16, scale factor 1.35; two width-32 ReLU hidden
layers and two real outputs. 600 prior-fitting updates, then 1200 full-data
updates; learning rate $5\times10^{-3}$; raster-TV weight $5\times10^{-3},(10^{-3}),2\times10^{-4}$ for AF $(64,16,4)$. \\
Raster Gaussian & 8000 primitives; coefficient, center, log-scale, and quaternion
learning rates $(3,1,3,3)\times10^{-3}$; stage lengths $(280,460,2260)$;
10\% of acquired locations per update. Relative TV weight $(0.12,0.0879,0.0594)$ for AF $(64,16,4)$. \\
B2B & 2400 primitives (8000 in the additional radial comparison); complex
coefficient, center, and covariance-factor learning rates
$(3,1,6)\times10^{-3}$; stage lengths $(280,460,2260)$ for coefficients,
then isotropic geometry, then full covariance; 10\% k-space batches. \\
IPG (proposed) & 8000 primitives; Fourier CSM with $L=125$ modes per coil;
coefficient, center, log-scale, and quaternion learning rates
$(3,1,3,3)\times10^{-3}$; stage lengths $(280,460,2260)$;
10\% k-space batches; Relative MC-TV weight $(0.1184,0.0879,0.0534)$ for AF $(64,16,4)$ and 
$N_{\mathrm{TV}}=8192$ samples per update. \\
\bottomrule
\end{tabular}
\end{table}

\subsection{Default setting of the additional experiments}
\label{app:additional_experiments}

Appendices~\ref{app:optimization} (initialization and staging ablation), \ref{app:additional_results}, \ref{app:scaling} and~\ref{app:data_term} report additional experiments.
Unless stated otherwise, every experiment uses the pipeline of Section~\ref{sec:method} and the protocol of Appendix~\ref{app:evaluation_protocol} unchanged: $128^3$ BrainWeb anatomies, 15 coils, 1024 in-out radial spokes (AF-16), $N_g=8000$ IPG primitives, the same initialization, schedule ($280/460/2260$ epochs) and MC-TV weight, and the same 19 evaluation subjects (s54 is reserved for development).

\section{Additional Reconstruction Results}
\label{app:additional_results}

\subsection{Quantitative comparison at AF-4}
\label{app:af4}

Table~\ref{tab:quantitative_af4} complements Table~\ref{tab:quantitative} with the third sampling density of the study, 4096 radial spokes (AF-4), at 50- and 100-dB SNR, using the same methods, settings, and 19 evaluation subjects. IPG ranks first at both noise levels. The larger B2B model ($N{=}8000$, 320k parameters) ranks second and clearly outperforms the parameter-matched $N{=}2400$ model (37.55 versus 35.14~dB at 50~dB and 37.95 versus 35.09~dB at 100~dB), whereas it is worse at AF-64 (Table~\ref{tab:quantitative}): with more measurements per coil-specific coefficient, its additional capacity becomes usable.

\begin{table}[h]
\caption{Reconstruction accuracy at AF-4 (4096 radial spokes) for 50 and 100~dB SNR on
simulation data, complementing Table~\ref{tab:quantitative} (same methods, settings and subjects). Values are
mean $\pm$ standard deviation across the 19 evaluation subjects; higher values are better for
both metrics. Best per condition in \textbf{bold}, second best \underline{underlined}. All non-IPG methods differ significantly from IPG (Holm-adjusted two-sided paired Wilcoxon, $p<0.01$).}
\label{tab:quantitative_af4}
\centering
\def\val#1#2{#1\,{\tiny$\pm$#2}}
\def\bst#1#2{\textbf{#1}\,{\tiny$\pm$#2}}
\def\snd#1#2{\underline{#1}\,{\tiny$\pm$#2}}
\setlength{\tabcolsep}{1pt}
\renewcommand{\arraystretch}{1.15}
\footnotesize
\begin{tabular}{l @{} r @{\hspace{8pt}}cc @{\hspace{8pt}}cc}
  \toprule
  & & \multicolumn{2}{c}{SNR=50~dB} & \multicolumn{2}{c}{SNR=100~dB} \\
 \cmidrule(r{8pt}){3-4} \cmidrule{5-6}
                 &  params  & \multicolumn{2}{c}{AF-4} & \multicolumn{2}{c}{AF-4} \\
 \cmidrule(r{8pt}){3-4} \cmidrule{5-6}
Method           & \#    & PSNR & SSIM & PSNR & SSIM \\
\midrule
iNUFFT                     & --     & \val{18.57}{0.28} & \val{.190}{.009} & \val{18.63}{0.28} & \val{.191}{.009} \\
SENSE-CG                   & 4194k  & \val{31.62}{0.59} & \val{.485}{.009} & \val{33.52}{0.70} & \val{.932}{.005} \\
CS-TV                      & 4194k  & \val{33.52}{0.73} & \val{.982}{.002} & \val{33.61}{0.74} & \val{.983}{.001} \\
HashINR                    & 92.16k & \val{31.39}{0.67} & \val{.951}{.005} & \val{31.57}{0.66} & \val{.956}{.005} \\
Raster Gauss.              & 96k    & \val{37.07}{0.51} & \val{.991}{.001} & \val{37.76}{0.53} & \val{.993}{.001} \\
B2B {\tiny ($N{=}2400$)}   & 96k    & \val{35.14}{0.51} & \val{.987}{.001} & \val{35.09}{0.51} & \val{.988}{.001} \\
B2B {\tiny ($N{=}8000$)}   & 320k   & \snd{37.55}{0.41} & \snd{.993}{.000} & \snd{37.95}{0.48} & \snd{.994}{.000} \\
\addlinespace
IPG (ours)                 & 96k    & \bst{38.18}{0.49} & \bst{.993}{.000} & \bst{39.11}{0.47} & \bst{.995}{.000} \\
\bottomrule
\end{tabular}
\end{table}

\subsection{Generalization to spiral (3D-cones) trajectories}
\label{app:spiral}

\begin{figure}[t]
\centering
\includegraphics[width=\textwidth]{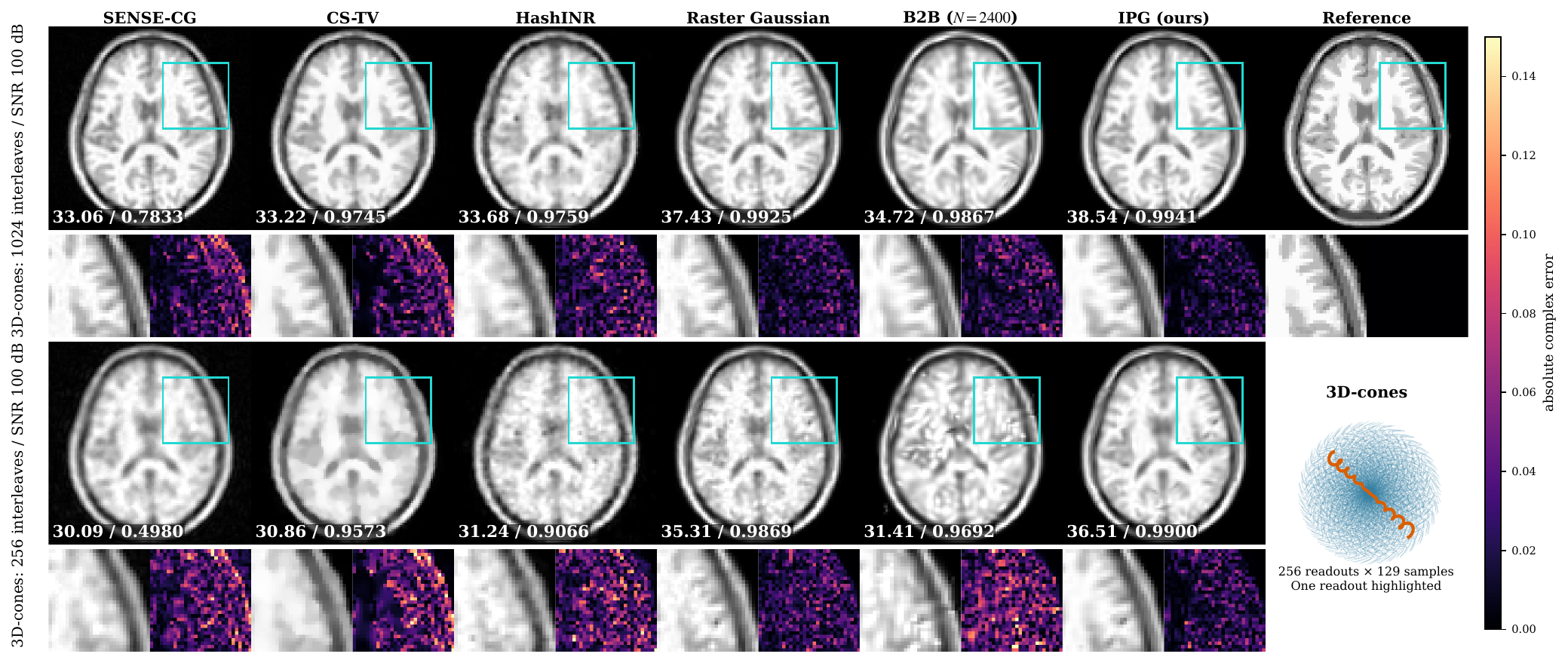}
\caption{Reconstruction comparison on s04 using 3D-cones spiral trajectories at 100-dB SNR, with 1024 (top) and 256 (bottom) interleaves. Each condition shows the central $x$--$y$ slice, a magnified ROI, and its absolute complex error. The rightmost panel illustrates the 3D-cones trajectory (256 interleaves, 129 samples per readout), with one readout highlighted in orange. Slice locations, ROIs, and display scales are matched across methods and with the radial results in Fig.~\ref{fig:main_results}. Annotations report full-volume PSNR/SSIM.}
\label{fig:spiral}
\end{figure}

The 3D-cones spiral trajectories match the radial ones in sample count per interleave and in
radial-frequency density, so both correspond to the $p=2$ row of Table~\ref{tab:cond}. All other settings are identical to
the radial experiments of Table~\ref{tab:quantitative}, except that the CS--TV
weights were re-selected on s54. Table~\ref{tab:spiral_cohort} reports the cohort statistics and Fig.~\ref{fig:spiral} one
evaluation subject. IPG ranks first at both acceleration factors, 1.40~dB (AF-64) and 1.26~dB (AF-16) above the raster Gaussian, against 1.00 and 1.16~dB with radial sampling.

\begin{table}[t]
\centering
\caption{Reconstruction accuracy with 3D-cones spiral trajectories at 100-dB SNR (256 and 1024
interleaves, i.e.\ AF-64 and AF-16; the radial counterparts are in
Table~\ref{tab:quantitative}). Values are mean $\pm$ standard deviation across the 19 evaluation subjects; higher
values are better for both metrics. Best per condition in \textbf{bold}, second best
\underline{underlined}. All non-IPG methods differ significantly from IPG (Holm-adjusted
two-sided paired Wilcoxon, $p<0.01$).}
\label{tab:spiral_cohort}
\newcommand{\val}[2]{#1\,{\scriptsize$\pm$#2}}
\newcommand{\bst}[2]{\textbf{#1}\,{\scriptsize$\pm$#2}}
\newcommand{\snd}[2]{\underline{#1}\,{\scriptsize$\pm$#2}}
\setlength{\tabcolsep}{4pt}
\renewcommand{\arraystretch}{1.15}
\footnotesize
\begin{tabular}{@{}l cc@{\hspace{8pt}}cc@{}}
\toprule
& \multicolumn{2}{c}{AF-64 (256 interleaves)} & \multicolumn{2}{c}{AF-16 (1024 interleaves)} \\
\cmidrule(r{8pt}){2-3}\cmidrule{4-5}
Method & PSNR & SSIM & PSNR & SSIM \\
\midrule
iNUFFT & \val{17.29}{.38} & \val{.147}{.006} & \val{18.22}{.29} & \val{.179}{.009} \\
SENSE--CG & \val{29.82}{.61} & \val{.485}{.018} & \val{33.02}{.67} & \val{.786}{.014} \\
CS--TV & \val{30.80}{.67} & \val{.957}{.004} & \val{33.20}{.70} & \val{.972}{.003} \\
HashINR & \val{30.89}{.56} & \val{.899}{.016} & \val{33.61}{.46} & \val{.975}{.002} \\
Raster Gaussian & \snd{35.18}{.56} & \snd{.986}{.001} & \snd{37.29}{.51} & \snd{.992}{.001} \\
B2B ($N=2400$) & \val{31.46}{.50} & \val{.969}{.002} & \val{34.78}{.51} & \val{.986}{.001} \\
\addlinespace
IPG (ours) & \bst{36.58}{.47} & \bst{.990}{.001} & \bst{38.55}{.45} & \bst{.994}{.000} \\
\bottomrule
\end{tabular}
\end{table}

\subsection{Additional qualitative reconstructions}
\label{app:additional_subjects}

\begin{figure}[h]
    \centering

    \includegraphics[
        width=\textwidth,
        height=0.84\textheight,
        keepaspectratio
    ]{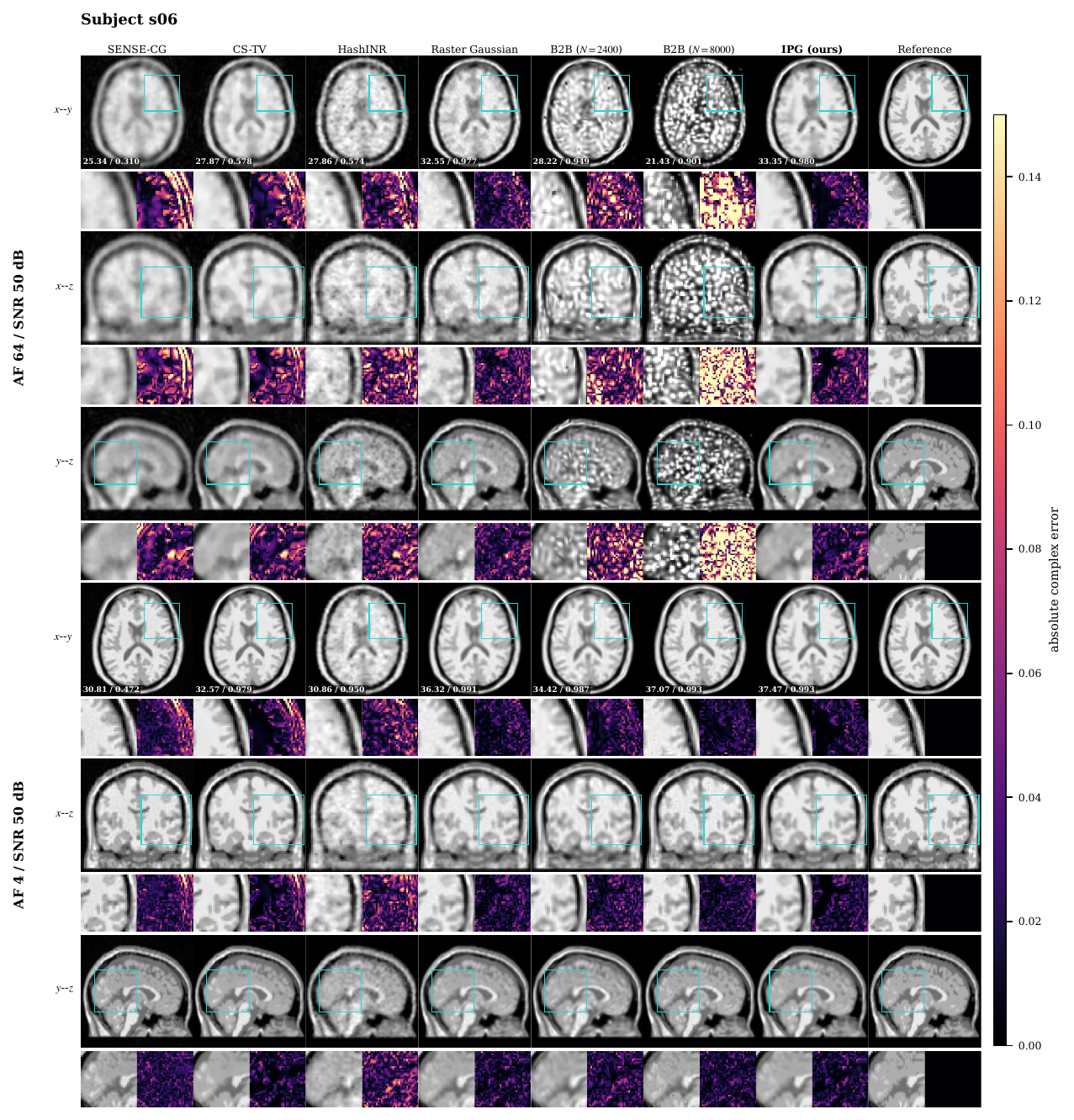}

    \caption{ Additional qualitative comparison for held-out subject s06 at 50-dB SNR under AF 64 and AF 4 acquisitions. 
Columns show SENSE--CG, CS--TV, HashINR, the rasterized Gaussian baseline, parameter-matched B2B ($N=2400$), primitive-count-matched B2B ($N=8000$), IPG, and the reference. 
For each acquisition, matched central $x$--$y$, $x$--$z$, and $y$--$z$ views are shown with corresponding ROI details and absolute complex errors. 
Numeric annotations report full-volume PSNR/SSIM. 
The higher-capacity B2B configuration is less accurate than parameter-matched B2B at AF 64 in this example, but improves substantially at AF 4. }
    \label{fig:supp_subject_s06}
\end{figure}

\begin{figure}[h]
    \centering

    \includegraphics[
        width=\textwidth,
        height=0.84\textheight,
        keepaspectratio
    ]{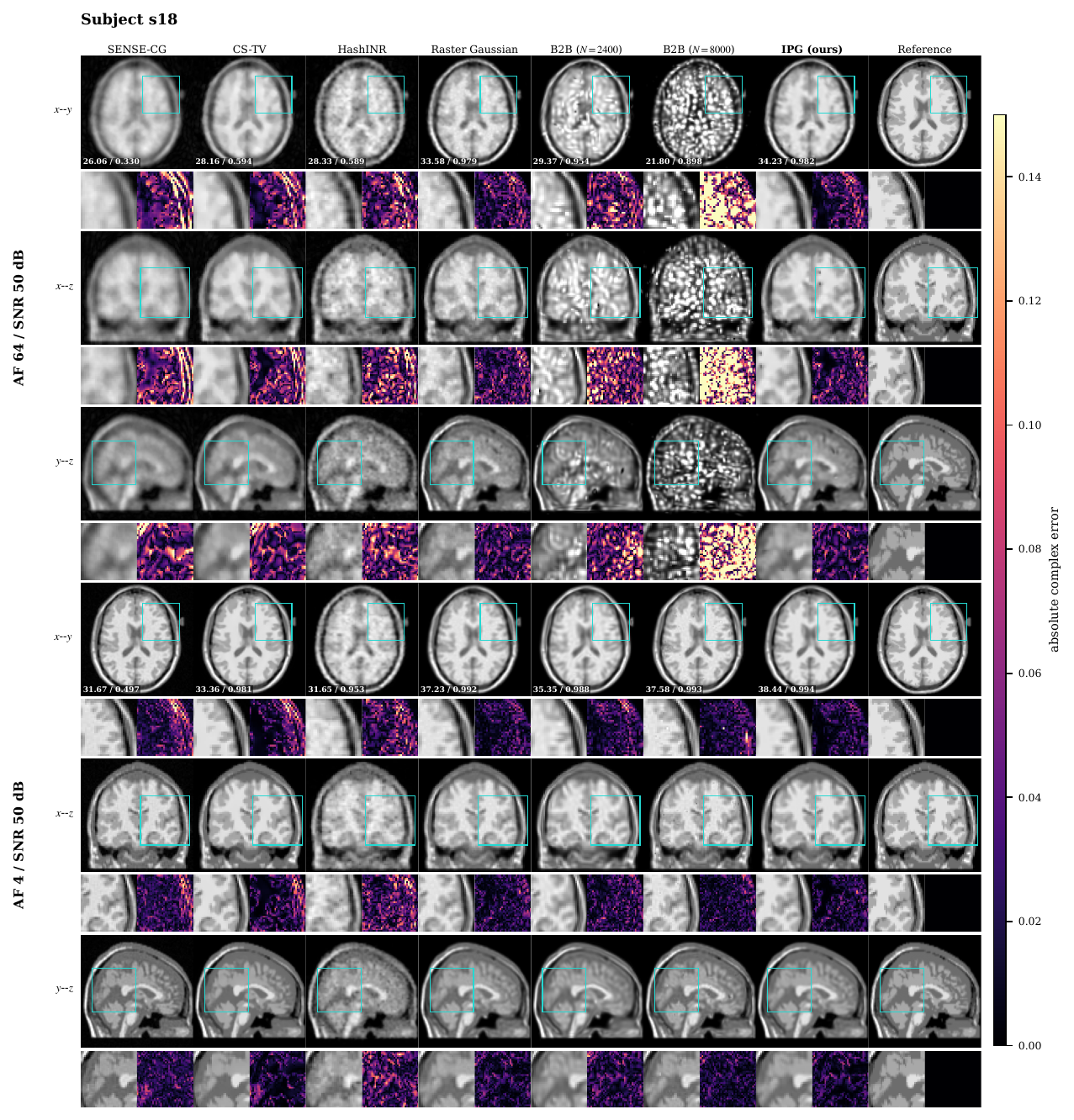}

    \caption{
    Additional qualitative comparison for held-out subject s18 at   50-dB SNR
    under AF 64 and AF 4 acquisitions. Same configuration as \ref{fig:supp_subject_s06}.
    }
    \label{fig:supp_subject_s18}
\end{figure}

Figures~\ref{fig:supp_subject_s06} and~\ref{fig:supp_subject_s18} provide additional qualitative comparisons on held-out evaluation subjects across orthogonal anatomical planes. 
We include both AF 64 and AF 4 acquisitions to complement the cohort-level results with a visual comparison of method behavior under strongly data-limited and data-rich regimes. 
Slice locations, ROIs, reconstruction display windows, and error scales are fixed across methods within each figure.

The two B2B configurations additionally illustrate a capacity--sampling interaction. 
B2B with $N=8000$ uses the same number of primitives as IPG but substantially more trainable parameters because each primitive carries coil-specific coefficients. 
In the severely undersampled AF 64 example, this higher-capacity B2B model performs worse than its parameter-matched $N=2400$ counterpart, whereas at AF 4 its reconstruction improves substantially. 
This behavior is consistent with the larger set of coil-dependent degrees of freedom being more difficult to constrain when measurements are limited. 
We therefore report both B2B configurations throughout the comparison rather than treating primitive count and parameter count as interchangeable notions of model capacity.

\section{Representation Capacity and Computational Cost}
\label{app:scaling}

We evaluate IPG with $N_g\in\{2000,4000,8000,16000,32000\}$ primitives at AF-16 and 100-dB SNR, keeping all other settings fixed. Each primitive has 12 real trainable parameters, and all runs use a dedicated NVIDIA H100 GPU.

\begin{table}[t]
\centering
\caption{Effect of Gaussian primitive count $N_g$ on reconstruction accuracy and computational cost at AF-16 and 100-dB SNR. Each primitive has 12 trainable parameters. Results are mean $\pm$ standard deviation over 19 evaluation subjects, measured on a dedicated NVIDIA H100 GPU. Time denotes total reconstruction time and memory denotes peak GPU memory during optimization.}
\label{tab:scaling}
\newcommand{\val}[2]{#1\,{\scriptsize$\pm$#2}}
\newcommand{\bst}[2]{\textbf{#1}\,{\scriptsize$\pm$#2}}
\newcommand{\snd}[2]{\underline{#1}\,{\scriptsize$\pm$#2}}
\setlength{\tabcolsep}{4pt}
\renewcommand{\arraystretch}{1.2}
\footnotesize
\begin{tabular}{@{}rr cccc@{}}
  \toprule
  $N_g$     & Params    & PSNR\,(dB)\,$\uparrow$   & SSIM\,$\uparrow$         & Time\,(s)\,$\downarrow$  & Memory\,(GB)\,$\downarrow$ \\
  \midrule
  2{,}000  & 24{,}000  & \val{34.58}{.54} & \val{.985}{.001} & \val{320}{4}   & \val{1.21}{.00}   \\
  4{,}000  & 48{,}000  & \val{36.64}{.48} & \val{.990}{.001} & \val{500}{5}   & \val{1.21}{.00}   \\
  8{,}000  & 96{,}000  & \snd{38.35}{.45} & \snd{.993}{.000} & \val{840}{9}   & \val{1.25}{.00}   \\
  16{,}000 & 192{,}000 & \bst{39.49}{.45} & \bst{.995}{.000} & \val{1535}{16} & \val{1.26}{.00}   \\
  32{,}000 & 384{,}000 & \bst{39.49}{.38} & \bst{.995}{.000} & \val{2995}{13} & \val{1.26}{.00}   \\
  \bottomrule
\end{tabular}
\end{table}

Table~\ref{tab:scaling} shows that reconstruction accuracy improves with the number of primitives, reaching 39.49~dB PSNR at $N_g=16{,}000$ before saturating. Thus, the $N_g=8000$ used in the main experiments is chosen for budget-matched comparisons rather than representing the accuracy limit of IPG. Runtime scales approximately linearly with $N_g$, while peak GPU memory increases only marginally (1.21--1.26~GB), owing to the tiled evaluation that avoids materializing the full sample--primitive interaction tensor.

Table~\ref{tab:baseline_profile} compares computational costs across methods on the same NVIDIA H100 GPU, whereas Table~\ref{tab:ablations} reports runtimes on an RTX 6000 Ada. IPG is approximately $4.9\times$ faster than the parameter-matched Raster Gaussian (840 versus 4145~s), despite the latter using an efficient CUDA-accelerated NUFFT implementation. IPG also achieves higher reconstruction accuracy with lower peak GPU memory (1.26 versus 1.65~GB).

\begin{table}[t]
\centering
\caption{Computational comparison at AF-16 and 100-dB SNR using 1024 radial spokes, $128^3$ resolution, and 15 coils. Results are mean $\pm$ standard deviation over 19 evaluation subjects on a dedicated NVIDIA H100 GPU. Time includes sensitivity calibration and initialization; memory denotes peak GPU memory during optimization.}
\label{tab:baseline_profile}
\newcommand{\val}[2]{#1\,{\scriptsize$\pm$#2}}
\newcommand{\bst}[2]{\textbf{#1}\,{\scriptsize$\pm$#2}}
\newcommand{\snd}[2]{\underline{#1}\,{\scriptsize$\pm$#2}}
\setlength{\tabcolsep}{4pt}
\renewcommand{\arraystretch}{1.15}
\footnotesize
\begin{tabular}{@{}l r ccc@{}}
  \toprule
  Method                       & Params        & Time\,(s)\,$\downarrow$    & Memory\,(GB)\,$\downarrow$ & PSNR\,(dB)\,$\uparrow$    \\
  \midrule
  iNUFFT                       & --            & \val{1}{0}      & \val{1.53}{.00}  & \val{18.14}{.29} \\
  SENSE--CG                    & 4{,}194{,}304 & \val{32}{1}     & \val{1.87}{.00}  & \val{31.24}{.62} \\
  CS--TV                       & 4{,}194{,}304 & \val{59}{1}     & \val{1.92}{.00}  & \val{32.98}{.68} \\
  HashINR                      & 92{,}160      & \val{192}{11}   & \val{2.72}{.00} & \val{31.29}{.66} \\
  B2B ($N{=}2400$, 300k steps)  & 96{,}000      & \val{847}{47}   & \val{1.23}{.00}  & \val{34.59}{.49} \\
  B2B ($N{=}8000$, 300k steps)  & 320{,}000     & \val{1921}{11}  & \val{1.29}{.00}  & \val{35.78}{.40} \\
  Raster Gaussian ($N{=}8000$)& 96{,}000      & \val{4145}{164} & \val{1.65}{.00}  & \snd{37.19}{.51} \\
  APG ($N{=}8000$)             & 96{,}000      & \val{879}{8}    & \val{1.26}{.00}  & \val{37.07}{.53} \\
  IPG ($N{=}8000$, ours)       & 96{,}000      & \val{840}{9}    & \val{1.26}{.00}  & \bst{38.35}{.45} \\
  \bottomrule
\end{tabular}
\end{table}

\section{Data-Consistency Term}
\label{app:data_term}

\subsection{Huber vs.\ L1 vs.\ L2}
\label{app:loss}

We compare the adaptive Huber loss in Eq.~\eqref{eq:loss-huber} with normalized L1 ($\sum|r|/\sum|y|$) and L2 ($\sum|r|^2/\sum|y|^2$) data-consistency terms at 100, 50, and 30~dB SNR. The MC-TV weight is tuned separately for each loss and noise level on the development subject s54, then fixed across the 19 evaluation subjects. All other settings remain unchanged.

\begin{table}[t]
\centering
\caption{Data-consistency term at AF-16. Each data term uses its own MC-TV weight, selected
per SNR on the development subject s54. Entries are mean $\pm$ sample standard deviation over the 19 evaluation subjects. Best per condition in \textbf{bold}, second best \underline{underlined}. The PSNR of L1 and L2 differ significantly from Huber in every condition (Holm-adjusted two-sided paired Wilcoxon, $p<0.01$).}
\label{tab:loss}
\newcommand{\val}[2]{#1\,{\scriptsize$\pm$#2}}
\newcommand{\bst}[2]{\textbf{#1}\,{\scriptsize$\pm$#2}}
\newcommand{\snd}[2]{\underline{#1}\,{\scriptsize$\pm$#2}}
\setlength{\tabcolsep}{5pt}
\renewcommand{\arraystretch}{1.2}
\footnotesize
\begin{tabular}{@{}ll cc@{}}
\toprule
Setting & Data term & PSNR\,(dB)\,$\uparrow$ & SSIM\,$\uparrow$ \\
\midrule
\multirow{3}{*}{\shortstack[l]{AF-16\\100-dB SNR}} & \textbf{Huber} & \bst{38.35}{.45} & \bst{.993}{.000} \\
 & L1 & \snd{38.25}{.46} & \snd{.993}{.000} \\
 & L2 & \val{37.22}{.43} & \val{.992}{.000} \\
\midrule
\multirow{3}{*}{\shortstack[l]{AF-16\\50-dB SNR}} & \textbf{Huber} & \bst{37.43}{.47} & \bst{.993}{.000} \\
 & L1 & \snd{37.17}{.44} & \snd{.992}{.000} \\
 & L2 & \val{36.92}{.42} & \val{.991}{.000} \\
\midrule
\multirow{3}{*}{\shortstack[l]{AF-16\\30-dB SNR}} & \textbf{Huber} & \bst{32.33}{.43} & \snd{.954}{.001} \\
 & L1 & \val{32.17}{.51} & \bst{.961}{.001} \\
 & L2 & \snd{32.22}{.40} & \val{.954}{.001} \\
\bottomrule
\end{tabular}
\end{table}

Table~\ref{tab:loss} shows that Huber consistently achieves the highest PSNR across all three noise levels. L1 performs comparably at 50 and 100~dB, while L2 becomes more competitive at 30~dB. 

The relative performance of these losses reflects how they weight $k$-space residuals. L2 emphasizes large residuals, typically concentrated at low spatial frequencies, whereas L1 gives smaller residuals greater relative influence at the cost of increased noise sensitivity. Adaptive Huber balances these behaviors by setting its quadratic-to-linear transition at the median residual magnitude, allowing the loss to adapt as optimization progresses.

We set $\alpha_{\mathrm H}=1$ so that the Huber threshold follows the median residual magnitude, and use stop-gradient to exclude its derivative from optimization. The numerical safeguard $\epsilon_{\mathrm H}=10^{-12}$ prevents division by zero, while $\epsilon_{\mathrm{TV}}=10^{-3}$ smooths the TV norm near zero to ensure differentiability. All values were fixed on the development subject.

\subsection{Density compensation}
\label{app:dcf}

We weight the per-sample data penalty by a trajectory density compensation: Pipe--Menon iterative weights computed by mri-nufft for the 3D radial AF-16 trajectory (the weights used by SENSE--CG), normalized to mean one and shared by all coils. For L2 the weight multiplies the squared residual, and for the adaptive Huber term it multiplies the Huber penalty; the normalizer is weighted in the same way and the adaptive threshold is unchanged, so unit weights reproduce the original terms exactly. Each DCF configuration keeps everything of its unweighted counterpart: voxel-domain initialization, staged schedule, noise realization, and MC-TV weight.

\begin{table}[t]
\centering
\caption{Density compensation (DCF) at AF-16 (1024 radial spokes), $N{=}8000$, 19 evaluation
subjects, mean $\pm$ SD. DCF: Pipe--Menon trajectory weights (mean 1) on the per-sample penalty
and its normalizer; initialization, schedule, noise and MC-TV weight are those of the
unweighted counterpart (Huber: submitted $8.79\times10^{-2}$; L2: 0 / 0 / $5\times10^{-4}$ at 100 / 50 / 30\,dB).
HF err.: relative error over $0.5\le|k|/k_{\mathrm{Nyq}}<1$. Best per column in \textbf{bold},
second best \underline{underlined}. Every DCF row differs significantly from its unweighted
counterpart unless marked (Holm-adjusted paired Wilcoxon, $p<0.01$; $^{*}0.01\le p<0.05$,
$^{\blacktriangledown}p\ge0.05$).}
\label{tab:dcf}
\def\val#1#2{#1\,{\scriptsize$\pm$#2}}
\def\bst#1#2{\textbf{#1}\,{\scriptsize$\pm$#2}}
\def\snd#1#2{\underline{#1}\,{\scriptsize$\pm$#2}}
\setlength{\tabcolsep}{3pt}
\footnotesize
\resizebox{\linewidth}{!}{%
\begin{tabular}{@{}l cc cc cc@{}}
\toprule
& \multicolumn{2}{c}{AF-16, 100\,dB} & \multicolumn{2}{c}{AF-16, 50\,dB} & \multicolumn{2}{c}{AF-16, 30\,dB} \\
\cmidrule(lr){2-3}\cmidrule(lr){4-5}\cmidrule(l){6-7}
Data term & PSNR\,$\uparrow$ & HF err.\,$\downarrow$ & PSNR\,$\uparrow$ & HF err.\,$\downarrow$ & PSNR\,$\uparrow$ & HF err.\,$\downarrow$ \\
\midrule
L2 & \val{37.22}{.43} & \val{.550}{.020} & \val{36.92}{.43} & \val{.568}{.021} & \snd{32.21}{.40} & \snd{.830}{.029} \\
L2 + DCF & \snd{38.37}{.48} & \snd{.457}{.017} & \val{37.39}{.44} & \val{.524}{.019} & \val{24.72}{.35} & \val{2.282}{.108} \\
Huber & \val{38.35}{.46} & \val{.469}{.016} & \snd{37.43}{.47} & \snd{.524}{.018} & \bst{32.25}{.53} & \bst{.821}{.020} \\
Huber + DCF & \bst{38.63}{.47} & \bst{.442}{.017} & \bst{37.62}{.42} & \bst{.509}{.019} & \val{27.57}{.26} & \val{1.575}{.083} \\
\bottomrule
\end{tabular}}
\end{table}

\begin{figure}[t]
\centering
\includegraphics[width=\textwidth]{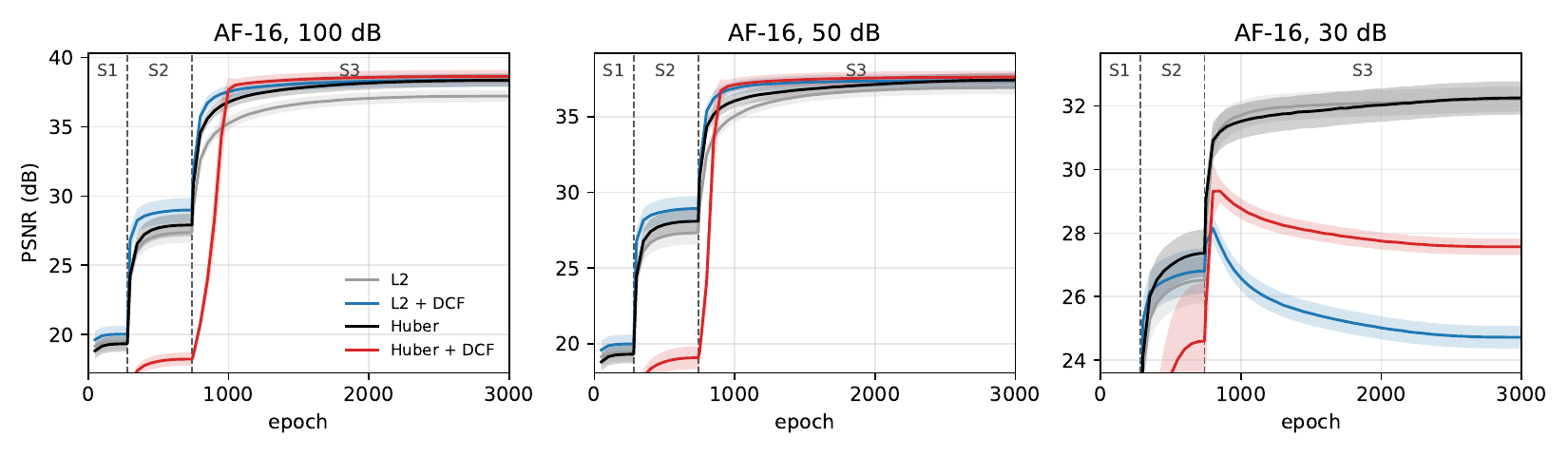}
\caption{Mean PSNR over the 19 evaluation subjects versus training epoch for the four data terms of Table~\ref{tab:dcf}; shaded bands: $\pm$1 SD across subjects. Dashed lines mark the optimization stages: S1 weights only, S2 adds positions, S3 adds covariances.}
\label{fig:dcf_conv}
\end{figure}

Table~\ref{tab:dcf} shows that at 100 and 50~dB, DCF improves both data terms and lowers the high-frequency error: L2 gains 1.15 and 0.46~dB, and Huber 0.28 and 0.19~dB (all $p<0.01$). The gain is largest for L2, whose unweighted gradient is dominated by the densely sampled, high-energy $k$-space center; Huber already reduces this imbalance, and Huber with DCF is the best configuration at both SNRs. At 30~dB, DCF is clearly harmful (L2: $-7.5$~dB, Huber: $-4.7$~dB), and the high-frequency error exceeds one, i.e., the high band contains more error than signal. The training curves (Fig.~\ref{fig:dcf_conv}) show why: both DCF configurations peak shortly after S3 starts ($\approx$800 epochs; 28.2 and 29.3~dB) and then decline while the unweighted configurations keep improving, which indicates that noise is being fitted in the up-weighted outer $k$-space. Even the best intermediate iterate remains 3--4~dB below the unweighted configurations.

\section{Coil-Sensitivity Parameterization Study}
\label{app:csm_parameterization}

We study the sensitivity representation independently of object reconstruction by fitting the Fourier and isotropic-Gaussian models to the same 15-coil calibration maps and evaluating both against the simulation-only sensitivities over the object support.

\paragraph{Approximation accuracy and capacity.} 
The Fourier sensitivity model contains $L$ complex coefficients, or $2L$ real parameters, per coil. 
An isotropic-Gaussian mixture with $K$ components contains $6K$ real parameters per coil: three center coordinates, one scale, and one complex coefficient per component~\citep{singh2024mrblob}. 
Figure~\ref{fig:csm_capacity_main} reports relative complex $\ell_2$ error as these capacities vary.

At the reconstruction operating points, Fourier $L=125$ uses 250 real parameters per coil and obtains relative CSM error $0.0358$, whereas the isotropic-Gaussian $K=64$ model uses 384 parameters per coil and obtains error $0.0619$. 
Increasing the Gaussian model to $K=125$ reduces its error to $0.0461$ but requires 750 real parameters per coil, remaining less accurate than Fourier $L=125$ in this experiment.

\begin{figure}[h]
    \centering
    \includegraphics[width=0.94\textwidth]{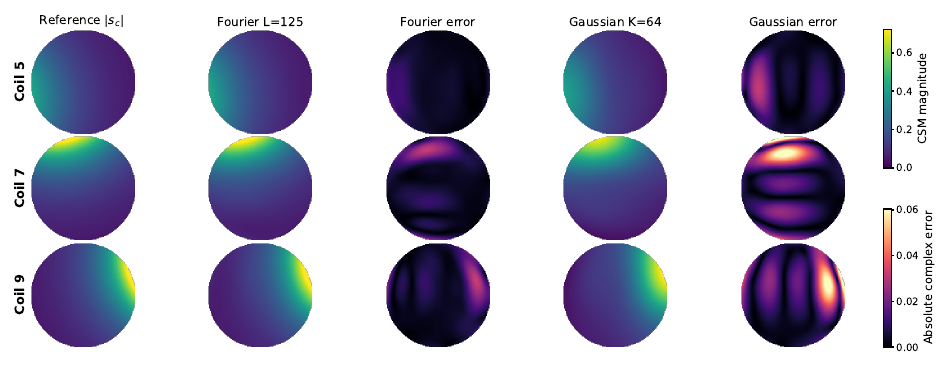}
    \caption{
    Central $x$--$y$ CSM magnitude and absolute complex error for three
    representative coils in the $128^3$, 15-coil simulation. Errors are
    computed against the simulation-only reference; magnitude and error maps
    use separate shared scales.
    }
    \label{fig:csm_parameterization}
\end{figure}

\paragraph{Forward-model cost.} 
A Gaussian sensitivity representation also preserves analytical closure because the product of an object Gaussian and a sensitivity Gaussian is a Gaussian. 
However, each coil-component--object-primitive pair produces a distinct Gaussian. 
Evaluating $M$ samples therefore has complexity $ \mathcal{O}\!\left(LM(N_g + C)\right) $ versus $ \mathcal{O}\!\left(KMN_gC\right) $ in~\cite{singh2024mrblob} because the Fourier formulation evaluates the $N_g$-dependent shifted spectra once and subsequently combines them across coils, whereas the Gaussian-product form does not admit the same coil-wise factorization.

For the operating points used in Table~\ref{tab:ablations}, $N_g=8000$, $L=125$, $C=15$, and $K=64$. 
The primitive-dependent term therefore contains $LN_g=1.00$ million primitive--mode interactions for the Fourier formulation, compared with $CKN_g=7.68$ million primitive--coil-component interactions for the Gaussian model per sampled frequency. 
The corresponding complete reconstruction runs require 1382~s and 3837~s, respectively.

\begin{figure}[h]
    \centering
    \includegraphics[width=0.72\textwidth]{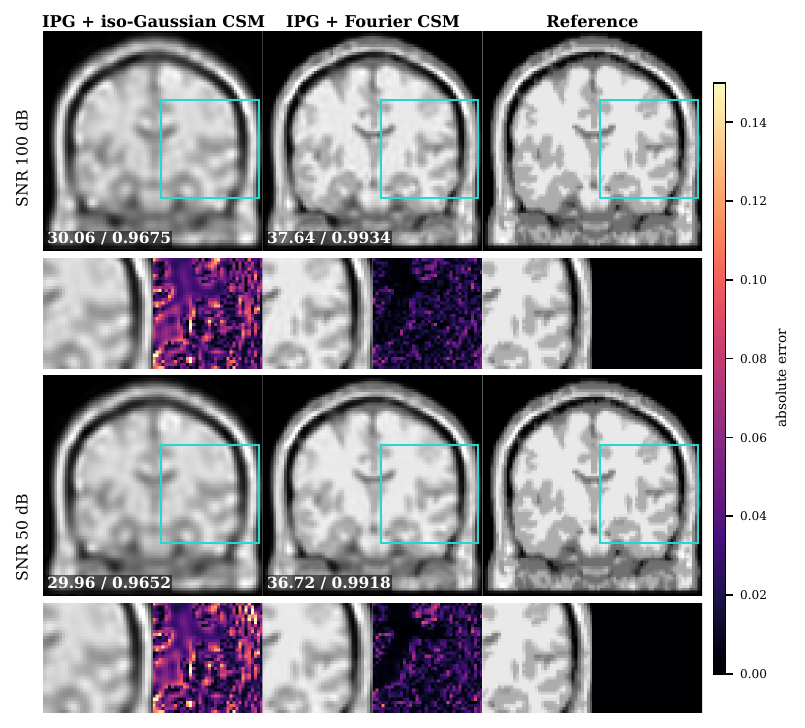}
    \caption{ Fourier and isotropic-Gaussian sensitivity models for held-out subject s06 at radial AF 16 under 50- and 100-dB SNR. 
Both reconstructions use the same IPG object representation; only the coil-sensitivity parameterization differs. 
Numeric annotations report full-volume PSNR/SSIM. }\label{fig:ablation_csm}
\end{figure}

\paragraph{Downstream reconstruction.} 
Figure~\ref{fig:ablation_csm} shows the corresponding reconstruction comparison on held-out subject s06. 
Both arms use the same IPG object representation and differ only in the fitted sensitivity model.

\section{Reproducibility}
\label{app:reproducibility}
The forward model is specified in closed form in Section~\ref{sec:method}: Eq.~\eqref{eq:ipg-kspace} for the IPG spectrum and Eq.~\eqref{eq:multicoil} for the multi-coil operator, with all analytical derivatives in Appendix~\ref{app:grads}. 
The objective, including the adaptive Huber threshold and the Monte Carlo TV estimator with its scaling convention, is given in Section~\ref{sec:objective}; initialization and the three-stage optimization schedule are in Appendix~\ref{app:optimization}, and every numerical hyperparameter, selected on the development subject is in Table~\ref{tab:hyperparameters}.

Appendix~\ref{app:evaluation_protocol} specifies the development/evaluation split, the noise model, the exact metric definitions and the optimization budget of every method. 
The anatomies are the public BrainWeb phantoms~\citep{kwan1999mri} and the analytical simulation follows \citet{guerquin2012phantoms,ngo2016realistic}; trajectories and noise realizations are generated from fixed seeds and shared across methods. 
The source code for the proposed method and the baselines is available at \url{https://github.com/JoosenLi/FD-Gauss}.

\end{document}